%% file: main.tex
\documentclass[acmsmall,screen]{acmart}
\usepackage{graphicx,booktabs,mathtools,stmaryrd,enumitem,subcaption}
\usepackage[ruled,vlined]{algorithm2e}
\acmJournal{TOSEM}
\setcopyright{none}\renewcommand\footnotetextcopyrightpermission[1]{}

\newcommand{\toolname}{\textsc{VulFix2Rule}}
\newcommand{\vuln}{v}\newcommand{\fix}{x}
\newcommand{\sem}[1]{\llbracket #1 \rrbracket}
\newcommand{\lat}{\sqsubseteq}

\newcommand{\RECengine}{0.523}\newcommand{\RECengineDev}{0.472}
\newcommand{\RECsearch}{0.731}\newcommand{\RECsearchDev}{0.733}
\newcommand{\RECselftrain}{0.789}\newcommand{\RECselftrainDev}{0.793}
\newcommand{\RECclaude}{0.750}\newcommand{\RECclaudeDev}{0.744}

\newcommand{\RECreplicate}{0.790\,$\pm$\,0.003}
\newcommand{\RECvuddy}{0.042}

\newcommand{\BNDrules}{1{,}678}\newcommand{\BNDseeds}{174}\newcommand{\BNDobs}{0.37}\newcommand{\BNDpred}{173}\newcommand{\BNDlambda}{109}\newcommand{\BNDocc}{24}\newcommand{\BNDoccLam}{11}
\newcommand{\CERTmed}{3.7}\newcommand{\CERTpninety}{63}\newcommand{\ZEROB}{78\%}
\newcommand{\VfourOff}{70.2}\newcommand{\VfourOn}{3.30}\newcommand{\VfourX}{21}\newcommand{\VfourRecOff}{0.776}\newcommand{\VfourRecOn}{0.731}

\newcommand{\parhead}[1]{\par\emph{#1.}\enspace\ignorespaces}
\newcommand{\rqanswer}[2]{\par\smallskip\noindent\fbox{\parbox{\dimexpr\linewidth-2\fboxsep-2\fboxrule\relax}{\textbf{Answer to RQ#1.} #2}}\par\smallskip}
\newcommand{\runin}[1]{\par\emph{#1}\enspace\ignorespaces}
\newenvironment{restated}[1]{\par\smallskip\noindent\textbf{#1.}\enspace\itshape\ignorespaces}{\par\smallskip}
\begin{document}
\title{A Fix Is a Specification: Synthesizing Vulnerability Detection Rules with Provable Alert Bounds}
\author{Ruitao Feng}
\orcid{0000-0001-9080-6865}
\authornote{Corresponding author.}
\email{ruitao.feng@scu.edu.au}
\affiliation{\department{Faculty of Science and Engineering}\institution{Southern Cross University}\city{Bilinga}\state{Queensland}\country{Australia}}
\author{Haifeng Shen}
\orcid{0000-0002-8221-981X}
\email{haifeng.shen@scu.edu.au}
\affiliation{\department{Faculty of Science and Engineering}\institution{Southern Cross University}\city{Bilinga}\state{Queensland}\country{Australia}}
\author{Zhenchang Xing}
\orcid{0000-0001-7663-1421}
\email{zhenchang.xing@anu.edu.au}
\affiliation{\institution{CSIRO's Data61}\city{Canberra}\country{Australia}}
\affiliation{\institution{Australian National University}\city{Canberra}\country{Australia}}
\author{Yang Liu}
\orcid{0000-0001-7300-9215}
\email{yangliu@ntu.edu.sg}
\affiliation{\department{School of Computer Science and Engineering}\institution{Nanyang Technological University}\city{Singapore}\country{Singapore}}
\begin{abstract}
A security fix specifies its flaw: the code before it is vulnerable, and the code after it is not. The flaw often survives in sibling functions, older releases and vendored copies. Clone detectors miss copies that look different. Language-model checkers alert without limit. We turn each fix into an acceptance test for static-analysis rules. A rule must fire on the vulnerable function, stay silent on the fixed one and rarely alert elsewhere. \toolname{} synthesizes rules that pass this test. Its monotone rule language lets it enumerate the most general accepted rules exactly. It also bounds how often they fire on unseen code. Without any model, \toolname{} finds 0.731 of the recurrences of 211 test fixes from 16 C projects, at 3.3 held-out alerts per fix. On siblings sharing at most half their tokens with the fixed function, it finds 0.511, and a tuned near-clone search 0.022. On 406 C++ and 154 recent C fixes, evaluated once after freezing the design, it finds 0.770 and 0.745. Behind the same test, a frontier model's held-out alerts drop from 8.6 to 0.9 per fix. A separate scan of 14,795 repositories found 521 unpatched (repository, CVE) pairs, and we privately reported 240.
\end{abstract}
\maketitle
\input{sections/intro}
\input{sections/overview}
\input{sections/rulelang}
\input{sections/synthesis}

\input{sections/guarantees}
\input{sections/proposers}
\input{sections/eval}
\input{sections/related}
\input{sections/discussion}
\input{sections/conclusion}
\input{sections/ai_use}
\input{sections/data_availability}
\bibliographystyle{ACM-Reference-Format}
\bibliography{refs}
\appendix
\input{sections/ethics}
\input{sections/appendix_proofs}
\input{sections/appendix_eval}
\end{document}

%% file: sections/intro.tex
\section{Introduction}
\label{sec:intro}

A security fix repairs one function, but the flaw it corrects often survives elsewhere. It survives in sibling
functions with the same mistake, in release branches that never received the fix, and in projects that vendor a copy
of the code~\cite{kim2017vuddy,woo2022movery}. We scanned 14,795 popular C/C++ repositories on GitHub. Outside test code, 183 repositories other than
the fixed projects contain 2,488 near-copies of a function fixed in our benchmark that lack the fix. Of these
copies, 769 have been renamed. Each fix is a precise and free example of a bug and its correction. In principle, it could be turned automatically into a static-analysis rule that finds every other instance of the same flaw.

Two lines of work pursue this goal. Clone- and signature-based detectors (\textsc{Vuddy}~\cite{kim2017vuddy},
\textsc{Mvp}~\cite{xiao2020mvp}, \textsc{Movery}~\cite{woo2022movery}, \textsc{Fire}~\cite{feng2024fire}) describe what
the vulnerable function \emph{looks like}. They are precise, but they miss a sibling that has the same flaw in a
different shape. A newer line asks a language model to \emph{write} a checker, either from the
patch~\cite{knighter2025} or from a rule description~\cite{liu2026codechecker}. Such checkers generalize, but nothing
limits how often they fire on code that no one has examined. On our benchmark, a frontier model's rules, deployed without any check, raise 8.6 alerts per fix on unseen code of the project. They also match fixed versions of recurrences 29 times.

This paper turns one fix into rules that find its other instances. The only input is a fix, which we call a
\emph{seed}, consisting of a vulnerable function $\vuln$ and its patched version $\fix$. The output is a set of rules for a rule-based static analyzer that a team already runs. These rules
should fire on other occurrences of the flaw (its \emph{recurrences}), including siblings with a different shape, and
they should raise few alerts on the project's correct code. Before deployment, they should also come with a guarantee
on how often they fire on the part of the project they were not built from.

Our key observation is that a fix and its project already specify which rules are acceptable. A rule must fire on
$\vuln$, must stay silent on $\fix$, and must raise few alerts on the rest of the project. \toolname{} turns the fix pair
and the project into an executable \emph{acceptance test} that every rule must pass, whatever its source. The test rejects a model's unsafe rules, but it accepts many rules, and the rule language decides which ones. We build
rules from the statements and conditions of the vulnerable function. Each of them becomes an \emph{atom} written at one
of four levels of abstraction with its own variables, so the order on rule states is a product of per-statement chains.
Making a rule more general can then only make it match more functions (\emph{monotonicity}), and every rule more
specific than an accepted one is accepted too. This property makes the accepted rules searchable without a model, and the small rule class lets us bound their alerts on unseen code.

\toolname{} works in three stages (Figure~\ref{fig:overview}). It turns the fix and its project into four checks (V1--V4). It then enumerates the most general rules of up to two atoms that pass them. Finally, it bounds how often these rules fire on the half of the project's files that the search never reads. A model or a human may propose further rules, but only the test decides what is deployed.

We evaluate \toolname{} on 426 real fixes from 16 C projects, split into a development half and a test half of 211 fixes. We monitored results on both halves while developing the method, so we also test it on fixes collected after the design was frozen. Without any model, \toolname{} finds \RECsearch\ of the test
recurrences (mean over siblings and prior releases). It raises 3.3 alerting functions per fix on the half of each
project's files that it never sees. The clone detectors \textsc{ReDeBug} and \textsc{Vuddy} find 0.394 and \RECvuddy. On siblings that share at most half their tokens with the seed, \toolname{} finds 0.511 and \textsc{ReDeBug} 0.111. An idealized near-clone search of our own finds 0.618 overall but 0.022 of these siblings, and the two together find 0.820. The fixes collected after the freeze are 406 C++ fixes and 154 C fixes of CVEs published since July 2026, each evaluated once. On them \toolname{} finds 0.770 and 0.745, against 0.304 and 0.324 for \textsc{ReDeBug}. Behind the same acceptance test, a frontier model's rules raise 0.9 alerts per fix on unseen code
instead of 8.6, while their recall drops from 0.880 to 0.804. Our separate near-clone and patch-presence scan of 14,795 popular repositories found 521 still-unpatched (repository, CVE) pairs. On November 7, 2026, we privately
reported the 240 whose CVE names the affected code. Of these, 125 concern CVEs rated high or critical (CVSS 7.0 or above).

Our contributions are as follows.
\begin{itemize}[leftmargin=1.2em,itemsep=1pt,topsep=2pt]
  \item \textbf{An acceptance test from a fix and its project.} Its four checks (V1--V4) face every rule source and need no labels (\S\ref{sec:synthesis}, \S\ref{sec:proposers}).
  \item \textbf{A monotone rule language.} Finding the smallest accepted rule is NP-hard (Theorem~\ref{thm:hard}), but small accepted rules are enumerated exactly (Theorem~\ref{thm:complete}). One check per recurrence decides whether any accepted rule can reach it (Theorem~\ref{thm:ceiling}).
  \item \textbf{Guarantees on unseen code.} An alert bound holds for every rule the search could return (Theorem~\ref{thm:bound}), and a certificate for any rule fixed beforehand (Proposition~\ref{prop:cert}).
  \item \textbf{An evaluation.} We test on 426 C, 406 C++ and 154 later C fixes against clone, signature and language-model baselines, on two analyzers, with a scan of 14,795 repositories (\S\ref{sec:eval}).
\end{itemize}

%% file: sections/overview.tex
\section{Overview}
\label{sec:overview}

\begin{figure*}[t]\centering\includegraphics[width=\textwidth]{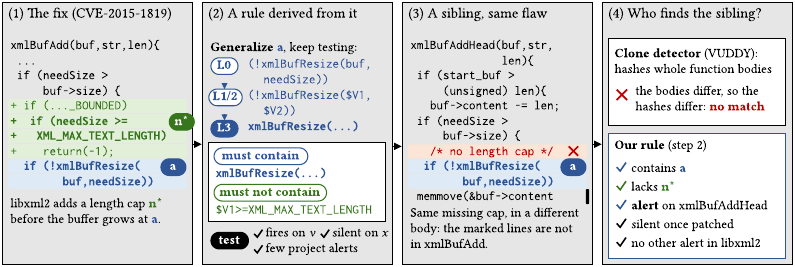}
\Description{Motivating example: a libxml2 fix for CVE-2015-1819, a sibling with the same flaw in a different shape, and the rule derived from the fix that finds it.}
\caption{From one fix to a detector, on real libxml2 code. (1) The fix for CVE-2015-1819 adds a length cap $n^\star$ before the resize call $a$ in \texttt{xmlBufAdd}. We write $v$ for this function before the fix (vulnerable) and $x$ for it after the fix. (2) Our method generalizes $a$ level by level while the rule still fires on $v$ and stays silent on $x$ (L1 and L2 coincide, since $a$ has no literal). It keeps $n^\star$ as a negative. (3) The sibling \texttt{xmlBufAddHead} has the same missing cap in a different body. (4) A function-hash clone detector misses it. The rule fires on it and stays silent once it is patched.}
\label{fig:motivating}\end{figure*}
\begin{figure*}[t]\centering\includegraphics[width=\textwidth]{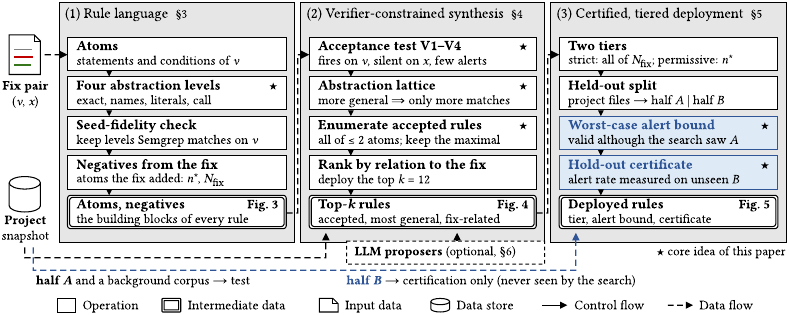}
\Description{Pipeline overview in three stages: the fix and its project become the acceptance test V1 to V4, the search enumerates maximal accepted rules, and the bound certifies their alerts on the unseen half.}
\caption{The pipeline, one box per module of \S\S\ref{sec:rulelang}--\ref{sec:proposers}. Starred boxes are the paper's core ideas. Square boxes are operations and double-framed boxes their outputs. Solid arrows are control flow and dashed arrows data flow. $v$ and $x$ are the function before and after the fix. In every figure, green marks code the fix added (negatives) and red a rejection. Blue marks the atoms a rule must contain in Figures~\ref{fig:motivating}, \ref{fig:stage1} and~\ref{fig:stage2}, and the held-out half $B$ with its guarantees in Figures~\ref{fig:overview} and~\ref{fig:stage3}. Figures~\ref{fig:stage1}--\ref{fig:stage3} run each stage on the example.}
\label{fig:overview}\end{figure*}

\parhead{A fix is a specification}
Figure~\ref{fig:motivating} shows the idea on one real fix. libxml2 fixed CVE-2015-1819 by adding a length cap to
\texttt{xmlBufAdd} (Step~1), and the same commit had to patch the sibling \texttt{xmlBufAddHead}. The sibling has the
same missing cap in a different body (Step~3), so a detector that hashes functions flags only the original. We start from the fix instead. A detector must \emph{fire} on the old version, stay \emph{silent} on the new one, and raise few
alerts on the rest of the project. Steps~2 and~4 show the rule and its findings.

\parhead{Rules and how to generalize them}
A rule (\S\ref{sec:rulelang}) lists \emph{positive} atoms, which must appear
in a function, and \emph{negative} atoms, which must not. An atom is one statement or condition of the vulnerable
function at one of four abstraction levels, from the exact tokens (L0) to a bare call (L3)
(Figure~\ref{fig:stage1}). Dropping an atom or raising its level can only add matches (Lemma~\ref{lem:mono}), so if a rule passes the test, every more specific rule passes too
(Figure~\ref{fig:stage2}(2)). The search therefore needs only the \emph{maximal}, most general accepted rules. The running fix has 33, one of which keeps only the resize call at L3 (Figure~\ref{fig:motivating}).

\parhead{Three stages}
Figure~\ref{fig:overview} shows the pipeline. \emph{(1) The rule language} (\S\ref{sec:rulelang}) builds the atoms at every level and keeps the levels that the
analyzer matches faithfully. It also collects the atoms the fix added as negatives.
\emph{(2) Verifier-constrained synthesis} (\S\ref{sec:synthesis}) lists every rule of at most two positive atoms that
passes the acceptance test V1--V4. It ranks the maximal ones by relation to the fix and deploys
the top $k$. \emph{(3) Certified, tiered deployment} (\S\ref{sec:guarantees}) gives each rule a strict and a permissive
version. Each version has a worst-case alert bound and a certificate on the half of the snapshot that the
search never saw. Model proposers are optional (\S\ref{sec:proposers}), and the same test filters their rules.

%% file: sections/rulelang.tex
\section{A Rule Language for Fix-Derived Detection}
\label{sec:rulelang}

We first define a small rule language that is independent of any particular analyzer and looks only at syntax, one
function at a time. This simplicity keeps the search tractable (\S\ref{sec:synthesis}) and yields the guarantees of
\S\ref{sec:guarantees}. Throughout, a \emph{function} $f$ is an abstract syntax tree. A \emph{corpus} is a finite set of function occurrences, each a function together with the file and position it comes from, so two identical functions in different files count twice. Matching looks only at the tree.

\begin{figure*}[t]\centering\includegraphics[width=\textwidth]{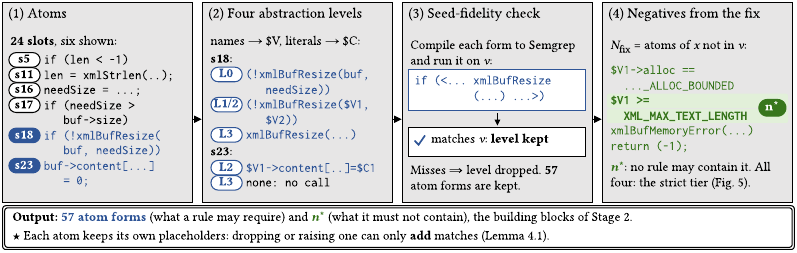}
\Description{Stage 1 on the running fix: atoms at four abstraction levels and the monotone order on rule states.}
\caption{Stage 1 on the running fix, one panel per module of Figure~\ref{fig:overview}. (2) Each atom has up to four levels. L1 and L2 coincide when a statement has no literal, and L3 needs a call. (3) A level is kept only if its compiled pattern still matches $v$. (4) The atoms the fix added form $N_{\text{fix}}$, and the cap $n^\star$ is the negative during the search.}
\label{fig:stage1}\end{figure*}
\subsection{Atoms and abstraction levels}
A rule is built from \emph{atoms}. An atom is one statement or branch condition of a function, written at one of four \emph{abstraction levels} $\ell \in L = \{0,1,2,3\}$. Each level forgets more detail than the one below:
\begin{itemize}
  \item $\ell=0$: the exact token sequence;
  \item $\ell=1$: identifiers replaced by placeholders (\emph{metavariables} such as \texttt{\$X}). Called functions, field names, type names, upper-case macros and all literals are kept;
  \item $\ell=2$: in addition, numeric, string and character literals replaced by placeholders;
  \item $\ell=3$: only the skeleton of the first call (e.g.\ $\$v = f(\dots)$); undefined for atoms without a call.
\end{itemize}
Statements are expression statements, declarations and returns other than a bare \texttt{return;}, \texttt{break;} or \texttt{continue;}, and conditions are those of \texttt{if}, \texttt{while}, \texttt{for}, \texttt{do} and \texttt{switch}. A form also records whether it comes from a statement or a condition. Placeholders are numbered in order of first occurrence. Two statements thus have the same form at level $\ell$ exactly
when they are equal up to a consistent renaming at that level. We write $\alpha_\ell(s)$ for the form of statement $s$
at level $\ell$. An \emph{atom} is a pair $a=(\ell,\varphi)$ of a level $\ell$ and a form $\varphi=\alpha_\ell(s)$ of some statement $s$. Two statements that agree at some level agree at every higher level at which they have a form. Formally, take a statement $s$ of $\vuln$ and any statement $t$ with $\alpha_\ell(s)=\alpha_\ell(t)$. If $\alpha_{\ell'}(s)$ is defined for some $\ell'\ge\ell$, then $\alpha_{\ell'}(t)$ is defined and equals $\alpha_{\ell'}(s)$ (\emph{level subsumption}). This holds by construction up to L2, since tokens are classified lexically
and each level renames the form below it. It can fail at L3 for calls through fields such as \texttt{p->f} and
\texttt{q->f} (228 of the 10{,}370 L3 atoms of the seeds, in 98 seeds). The implementation keeps their L3 form, and the results that assume level subsumption exclude them. Raising an atom's level \emph{generalizes} it, and Figure~\ref{fig:stage1}(2) shows the running fix's levels.

\subsection{Rules and their semantics}
A \emph{rule} is a pair $r=(P,N)$ of a finite set $P$ of \emph{positive} atoms and a finite set $N$ of
\emph{negative} atoms. Let $\alpha_\ell(f)$ be the set of atoms $(\ell,\alpha_\ell(t))$ of a function $f$. A function $f$ \emph{matches} an atom $a=(\ell,\varphi)$ of level $\ell(a)=\ell$, written $a\in\alpha_\ell(f)$, if
some statement or condition $t$ of $f$ has $\alpha_\ell(t)=\varphi$. A rule matches a function if all its positive
atoms occur in the function and none of its negative atoms does.
\begin{definition}[Rule semantics]\label{def:sem}
$\sem{r}$ is the set of functions matching every positive atom and no negative atom:
\begin{align*}
  \sem{(P,N)} = \{\, f \mid{}& \forall a\in P.\; a\in\alpha_{\ell(a)}(f) \\ &\wedge\; \forall b\in N.\; b\notin\alpha_{\ell(b)}(f)\,\}.
\end{align*}
\end{definition}
Each atom has its own placeholders, so a \texttt{\$V1} in one atom need not equal a \texttt{\$V1} in another, and a
rule therefore cannot say ``the variable checked here is the one used there'' (\S\ref{sec:discussion}). Separate variables make the rule order a product of per-statement chains, which simplifies Theorem~\ref{thm:ceiling}.

\subsection{Backends and seed fidelity}
\label{sec:fidelity}
A \emph{backend} is a rule-based analyzer that reports the functions a rule matches. Definition~\ref{def:sem} is the \emph{reference} semantics, which a backend only
approximates. We call a backend \emph{faithful} if it matches a function exactly when the atom occurs in it. Since
faithfulness cannot be checked in general, we check it on the seed (\emph{seed fidelity}). An atom level is used only if the backend's compiled pattern for that single atom matches $\vuln$. We call such
levels and their atoms \emph{faithful} and discard the others before the search (Figure~\ref{fig:stage1}(3)). Each kept
positive atom thus matches $\vuln$ in the backend as it does in the reference semantics. The search and the theory of \S\ref{sec:synthesis} use the reference semantics, computed on an index of atoms. Every
rule the search returns is then compiled and checked again against V1--V4 in the backend.
The two semantics can disagree on other functions, so only rules that pass
in the backend are deployed and certified.

\subsection{The synthesis problem}
A \emph{seed} is a pair $(\vuln,\fix)$ of the same function before and after a security fix, so $\vuln$ is vulnerable and $\fix$ is not. We are also given a
\emph{background corpus} $C_{\text{bg}}$ and a project \emph{snapshot} whose files are split into two parts, $A$ and $B_{\text{snap}}$. We also write $A$ for the corpus of all function occurrences in the files of $A$. The task is to synthesize a rule that fires on $\vuln$ and is silent on $\fix$. The rule must also raise few alerts
(functions or files it fires on) on code that the maintainers consider correct. \S\ref{sec:synthesis} makes ``few'' precise, and \S\ref{sec:guarantees}
states the guarantees.

%% file: sections/synthesis.tex
\section{Verifier-Constrained Synthesis}
\label{sec:synthesis}

\begin{figure*}[t]\centering\includegraphics[width=\textwidth]{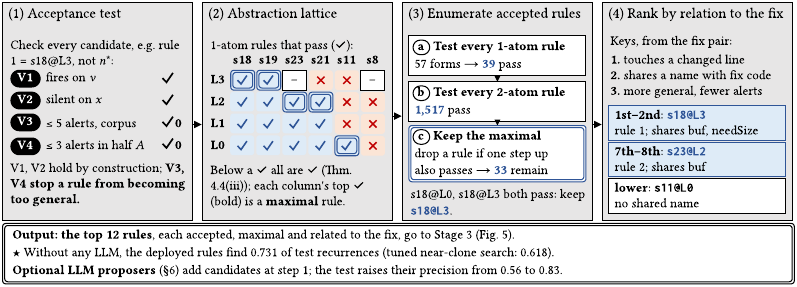}
\Description{Stage 2 on the running fix: the acceptance test for one rule and the enumeration of single-atom and two-atom rules.}
\caption{Stage 2 on the running fix, one panel per module of Figure~\ref{fig:overview}. (1) The acceptance test for rule~1. (2) Single-atom rules for six of the 24 slots. \checkmark{} means accepted, $\times$ not accepted (rejected by V3/V4, or the level is not kept), and -- no form. (3) Enumeration keeps the 33 rules of one or two atoms with no accepted one-step generalization. (4) The top 12 by relation to the fix are deployed.}
\label{fig:stage2}\end{figure*}
\subsection{The fix pair and the project budget as a specification}
\label{sec:spec}
A rule is \emph{acceptable} only if it tells the seed's two versions apart and raises few alerts on correct code. We encode this requirement as four checks, the \emph{verifier} $\mathcal{V}$. They are evaluated on the seed
$(\vuln,\fix)$, a background corpus $C_{\text{bg}}$, and half $A$ of a project snapshot.
\begin{description}
  \item[V1 (fires)] $\vuln\in\sem{r}$;
  \item[V2 (silent)] $\fix\notin\sem{r}$;
  \item[V3 (bounded background)] $|\sem{r}\cap C_{\text{bg}}|\le K$;
  \item[V4 (bounded snapshot)] $|\sem{r}\cap A|\le K_A$,
\end{description}
with $K=5$ and $K_A=3$ in our deployment; Figure~\ref{fig:stage2}(1) applies them to one rule of the running fix. A
rule is \emph{feasible} if it passes all four checks, and $\mathrm{Feas}$ denotes the set of feasible rules. The
background corpus stands for code that a rule should leave alone. It holds 3{,}337 functions from files changed by
other fix commits of the same projects, before and after those fixes. Of these, 32 come from seed commits, and
none is a recurrence of any seed. The half $A$ is a random half of the project's source files at its latest release
(\S\ref{sec:bound}).

The fix pair and the project play different roles. Positive atoms are taken from $\vuln$, and one atom that the fix added (defined below) keeps every rule silent on $\fix$. So V1 holds for every such rule, and V2 holds whenever the fix adds an atom. The project's alert limit (V3 and V4) keeps a rule from becoming too general. Without it, the search would
generalize until almost nothing of the seed remains, and dropping V4 alone makes alerts on unseen code about \VfourX\ times as many (\S\ref{sec:eval-fp}). No check needs ground-truth labels. The fix pair says what a rule must fire on and stay silent on, and the project's own code says how often it may fire.

\subsection{The abstraction lattice}\label{sec:lattice}
We call the statements and conditions $s_1,s_2,\dots$ of $\vuln$ its \emph{slots}. A \emph{fix-added atom} is an atom of $\fix$ at level~1 whose form does not occur in $\vuln$ at level~1, and $N_{\text{fix}}$ denotes their set. The negative $n^\star$ is the shortest fix-added condition (or statement, if the fix adds no condition), with ties broken lexically; on the running fix it is the length cap (Figure~\ref{fig:stage1}(4)). If $N_{\text{fix}}=\emptyset$, for instance because the fix only renames a variable, $n^\star$ is chosen in the same way among the atoms of $\fix$ at level~0 that $\vuln$ lacks. Either way $\fix$ matches $n^\star$ and $\vuln$ does not. We write $\mathcal{A}_\vuln$ for the atoms of $\vuln$ at every level at which they have a form, and $\mathcal{A}\subseteq\mathcal{A}_\vuln$ for the faithful ones. Let $L_i$ be the set of faithful levels of $s_i$; a slot with $L_i=\emptyset$ is always dropped. A \emph{generalization state} $g$ records, for each slot $i$, whether it is dropped or kept
and, if kept, at which level $g(i)\in L_i$. It stands for the rule $r(g)=(P(g),N^\star)$ with
$P(g)=\{(g(i),\alpha_{g(i)}(s_i))\mid i\text{ kept}\}$. The negative set $N^\star=\{n^\star\}$ is held fixed throughout
the search, with $N^\star=\emptyset$ if the fix adds no atom even at level~0 (\S\ref{sec:tiers} varies it afterwards). From here on, a rule of the search has positives $\emptyset\neq P\subseteq\mathcal{A}$ and negatives $N^\star$. Since $\vuln$ matches no atom of $N^\star\cup N_{\text{fix}}$, no choice of negatives from this set can make a rule miss $\vuln$. For rules in the lattice, V1 therefore always holds and V2 holds whenever $N^\star\neq\emptyset$, so only the alert limits V3--V4 restrict the search. For rules from a proposer, all four checks matter (\S\ref{sec:eval-main}).
States are ordered by
\begin{align*}
 g \lat g' \iff \forall i:\;& g'\text{ drops }i,\text{ or } g(i),g'(i)\text{ both}\\ &\text{kept with }g(i)\le g'(i),
\end{align*}
that is, $g'$ is obtained from $g$ by raising levels and dropping slots. This order is a finite lattice whose bottom
$\bot$, the most specific rule, keeps every slot at its lowest faithful level, and whose top $\top$ drops every slot.
Because a rule must keep at least one positive atom, $\top$ is never a candidate. Raising a level or dropping a slot is
a \emph{generalization step}, and such a step can only add matched functions.
\begin{lemma}[Monotonicity]\label{lem:mono}
Assume level subsumption (\S\ref{sec:rulelang}). If $g\lat g'$ then $\sem{r(g)}\subseteq\sem{r(g')}$. Consequently $|\sem{r(g)}\cap C|\le|\sem{r(g')}\cap C|$ for every
corpus $C$, and $\vuln\in\sem{r(g)}$ for every $g$.
\end{lemma}
\begin{proof}[Proof sketch]
Raising slot $i$ from $\ell$ to $\ell'\ge\ell$ replaces its positive atom by a subsuming one
($\alpha_\ell(s)=\alpha_\ell(s')\Rightarrow\alpha_{\ell'}(s)=\alpha_{\ell'}(s')$), which can only add matches. Dropping
a positive atom removes a conjunct, with the same effect. Since $N^\star$ is held fixed, each step yields a superset,
and $\subseteq$ is transitive. Every positive atom of $r(g)$ is $(\ell,\alpha_\ell(s_i))$ for a slot $s_i$, so $\vuln$ matches it through $s_i$, and $\vuln$ matches no atom of $N^\star$. Hence $\vuln\in\sem{r(g)}$ for every $g$.\footnote{Full proofs of all results in \S\ref{sec:synthesis} and \S\ref{sec:guarantees} are in Appendix~\ref{app:proofs}.}
\end{proof}
The implementation keeps $N^\star$ fixed exactly as analyzed. Lemma~\ref{lem:mono}, Corollary~\ref{cor:down} below and Theorem~\ref{thm:complete} therefore describe the reference search behind the numbers of \S\ref{sec:eval}. The exception is
62 of 3{,}411 deployed rules, on 37 seeds, that raise an L3 atom breaking level subsumption (\S\ref{sec:rulelang}). Theorem~\ref{thm:bound} and Proposition~\ref{prop:cert} do not assume it. In our Semgrep backend (\S\ref{sec:eval-setup}), 24{,}196 pairs of a deployed rule and a rule one step away showed no violation of the lemma on any evaluation corpus.

\begin{corollary}[Downward-closed feasibility]\label{cor:down}
V1 holds for every state. V2, V3, V4 are \emph{downward closed}: if $g\lat g'$ and $r(g')\in\mathrm{Feas}$, then $r(g)$
satisfies V2--V4. Hence every rule more specific than a feasible rule is feasible.
\end{corollary}
\begin{proof}
By Lemma~\ref{lem:mono}, $\sem{r(g)}\subseteq\sem{r(g')}$, so $\fix\notin\sem{r(g')}\Rightarrow\fix\notin\sem{r(g)}$
and the alert counts on $C_{\text{bg}}$ and $A$ can only shrink. V1 holds by Lemma~\ref{lem:mono}.
\end{proof}
By Corollary~\ref{cor:down}, the rules worth deploying are the \emph{maximal} feasible ones, the most general rules that still pass.

\subsection{Enumerating the small feasible rules}
\label{sec:enum}
A \emph{one-step generalization} of a rule drops one of at least two positive atoms or raises one to its next level in $\mathcal{A}$. We write $r\prec r'$ when $r'\neq r$ is reached from $r$ by such steps. A \emph{maximal feasible rule} is a feasible rule $r$ such that no feasible $r'$ has $r\prec r'$, i.e., a most-general rule that still passes the verifier. Every rule below a maximal rule is feasible too, but matches less.
Finding some maximal rule is easy. A greedy climb from $\bot$ (which is feasible whenever any rule is) takes
generalization steps while the verifier accepts them and ends at a maximal rule after polynomially many checks. Finding the smallest feasible rule is hard.

\begin{theorem}[Hardness of the smallest feasible rule]\label{thm:hard}
Deciding whether a seed admits a feasible rule with at most $m\ge1$ positive atoms is NP-complete, even with a single
abstraction level, $N^\star$ fixed and no snapshot. For every $\epsilon>0$, the least $m$ is not approximable within
$(1-\epsilon)\ln|C_{\text{bg}}|$ unless P$=$NP.
\end{theorem}
As for the shortest consistent conjunction of tree-structured attributes~\cite{haussler1988}, the reduction is from
\textsc{Set Cover}~\cite{feige1998,dinur2014}. Each atom plays a set, and each background function plays an element
that a rule stops matching once it requires an atom the function lacks. On our benchmark, every fix that has a feasible
rule of at most three atoms also has one of at most two.
For a fixed bound $m$, there are only $O(|\mathcal{A}|^m)$ candidates, so we list every rule with $m\le2$ exactly, and
Corollary~\ref{cor:down} prunes the list further. Since the levels of one slot form a chain, its feasible single-atom rules are exactly those at or below the highest
level at which it passes alone (Figure~\ref{fig:stage2}(2)). A two-atom rule can be maximal only if neither atom is
feasible alone at its level. From the feasible rules $F$, we keep those for which dropping an atom or raising one to its next faithful level leaves $\mathrm{Feas}$. These are exactly the maximal ones (Appendix~\ref{app:proofs}), and the running fix has 33 (Figure~\ref{fig:stage2}(3)). We rank them by how they relate to the fix.
Rules with an atom on a statement that the fix changes come first, followed by rules with an atom that shares a name
with changed or fix-added code. Within each group, more general rules come first (fewer atoms, higher levels, fewer
alerts on $C_{\text{bg}}$ and on $A$). The ranking thus depends on the fix pair, and alert counts only break ties. We deploy the top $k{=}12$ (Figure~\ref{fig:stage2}(4)) together with the rule of one greedy climb (the
\emph{engine}, \S\ref{sec:eval-setup}), with $k$ fixed before evaluation. \S\ref{sec:eval-lattice} compares the
ranking with generality alone.

\begin{algorithm}[t]
\LinesNumbered\caption{Enumeration of small feasible rules}\label{alg:enum}
\KwIn{atoms $\mathcal{A}$ of $\vuln$, each at every faithful level; negatives $N^\star$; budget $k$}
\KwOut{the top $k$ maximal feasible rules with at most two positive atoms, by relation to the fix}
$F\gets\{(\{a\},N^\star) : a\in\mathcal{A},\ (\{a\},N^\star)\in\mathrm{Feas}\}$\;
$F\gets F\cup\{(\{a,b\},N^\star)\in\mathrm{Feas} : a,b\in\mathcal{A}\}$, testing at most $4\cdot10^5$ pairs\;
$M\gets\{r\in F : \text{no one-step generalization of $r$ is in }\mathrm{Feas}\}$\;
\Return{the first $k$ rules of $M$ by (touches a fix-changed statement, shares an identifier with changed or fix-added code, atoms
ascending, level sum descending, alerts on $C_{\text{bg}}$, alerts on $A$)}
\end{algorithm}

\begin{theorem}[Correctness and completeness]\label{thm:complete}
Assume level subsumption. (i) Every rule Algorithm~\ref{alg:enum} returns is feasible. (ii) If the cap of $4\cdot10^5$ atom pairs on line~2 is
not reached, $F$ is the set of all feasible rules with at most two positive atoms, and $M$ is exactly the set of maximal
feasible rules with at most two positive atoms. (iii) For every slot $s_i$, $\{\ell : (\{(\ell,\alpha_\ell(s_i))\},N^\star)\in\mathrm{Feas}\}$
is an initial segment of the faithful levels of $s_i$.
\end{theorem}
The cap cuts the list for 15 of the 426 seeds. All three parts refer to the reference semantics. After the backend re-check, the deployed rules pass V1--V4 in the backend but need not be its maximal feasible rules.

\subsection{The language ceiling and the selection problem}
\label{sec:ceiling}
Monotonicity also tells us which recurrences the language can reach at all. For a function $p$, let
$\mathcal{A}_p$ be the faithful atoms of $\vuln$, at every level, whose forms occur in $p$. We order atom sets by
generalization (drop an atom, or raise one to its next faithful level).
\begin{theorem}[Witness and ceiling]\label{thm:ceiling}
Assume $\mathcal{A}_p\neq\emptyset$. Some feasible rule with negatives $N^\star$ fires on $p$ iff
$p$ matches no atom of $N^\star$ and $(\mathcal{A}_p,N^\star)$ is feasible. Under level subsumption, every such $p$ is matched by a maximal
feasible rule whose atoms lie in $\mathcal{A}_p$.
\end{theorem}
The rule $(\mathcal{A}_p,N^\star)$ is the most specific rule that fires on $p$. By Corollary~\ref{cor:down}, it is feasible whenever some rule with these negatives fires on $p$ and is feasible. One verifier call per recurrence thus decides
whether any rule of the search's form, of any size, can find it, and the maximal rules reach every such recurrence.
Rules with other fix-added negatives could reach 4 more test recurrences (\S\ref{sec:eval-proposers}). Choosing which
$k$ maximal rules to deploy then becomes a \textsc{Max Coverage} problem over the recurrences
(Corollary~\ref{cor:select} in Appendix~\ref{app:proofs}). The problem is NP-hard. Greedy selection gets within $1-1/e$
of the optimum~\cite{nemhauser1978}, and nothing better is possible unless P$=$NP~\cite{feige1998}. At deployment time the recurrences are unknown, so Algorithm~\ref{alg:enum} orders rules by their relation to the fix
instead, and \S\ref{sec:eval-proposers} measures how close this order comes.

%% file: sections/guarantees.tex
\section{Certified, Tiered Deployment}
\label{sec:guarantees}

\begin{figure*}[t]\centering\includegraphics[width=\textwidth]{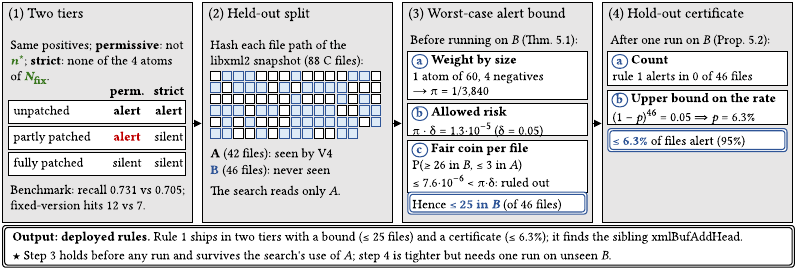}
\Description{Stage 3 on the running fix: the two tiers of negatives and the alert bound computed for one rule.}
\caption{Stage 3 on the running fix, one panel per module of Figure~\ref{fig:overview}. (1) The two tiers differ only in their negatives (the three functions are schematic). (2) The real split of libxml2's 88 C files. (3) Theorem~\ref{thm:bound} for rule~1, computed before it runs on $B$. Having 26 or more alerting files in $B$ with at most $K_A=3$ in $A$ has probability below $\pi\delta$. The weight $\pi$ counts all 60 atom forms of $\vuln$, including the 3 that fail the fidelity check. (4) The Clopper--Pearson bound of Proposition~\ref{prop:cert}, computed here on all of $B$ ($B_{\text{snap}}$) instead of $B'\subseteq B$.}
\label{fig:stage3}\end{figure*}

This section offers a deployer a strict and a permissive version of each rule. It also gives two guarantees that
bound a rule's alerts in code the search never saw (Figure~\ref{fig:stage3}).

\subsection{Two tiers from the negative dimension}
\label{sec:tiers}
The search fixes the positive part $P^\star$ of a rule, but the negatives can still vary. They range from the single atom the search uses, $N^\star=\{n^\star\}$ (\S\ref{sec:synthesis}), up to $N^\star\cup N_{\text{fix}}$, which adds every atom the fix added. Every set in between gives a feasible rule. V1 holds because $\vuln$ matches none of these atoms. Since adding a negative only removes matches, V2--V4 carry over from $(P^\star,N^\star)$. Both tiers are re-checked in the backend (Figure~\ref{fig:stage3}(1)).
\begin{description}[leftmargin=0em,itemsep=2pt,topsep=2pt]
  \item[\normalfont\emph{Permissive tier} $(P^\star, N^\star)$.] A maximal feasible rule with only the negatives it
    needs. It finds the most recurrences (triage).
  \item[\normalfont\emph{Strict tier} $(P^\star, N^\star\cup N_{\text{fix}})$.] The same positives, with every fix-added atom as
    a negative. A function that already contains any fix-added atom is excluded, as are most partial or reordered copies of the fix. It fires least and is meant to alert directly.
\end{description}
Since $\sem{(P^\star,N^\star\cup N_{\text{fix}})}\subseteq\sem{(P^\star,N^\star)}$, the strict rule matches a subset of what the
permissive rule matches, and it thus inherits every alert guarantee of the permissive rule.

\subsection{Two guarantees on held-out code}
\label{sec:bound}
The verifier limits a rule's alerts on the code that the synthesizer saw, namely the background corpus $C_{\text{bg}}$
and the half $A$. A deployer, however, cares about unseen code. We therefore split the files of each project snapshot into two parts of about equal size, $A$ and $B_{\text{snap}}$, by a hash of the source-file path. All functions of a file thus land in the same half
(Figure~\ref{fig:stage3}(2)). The search, the verifier and the ranking see only $A$, and no part of the pipeline reads
$B_{\text{snap}}$. We assume that the hash puts each file in either half independently with probability $\tfrac12$ (the
usual idealization of the parity of an MD5 hash, which the split uses). Files are thus the sampling unit of both guarantees, and a file counts as alerting if a rule fires on at least one of its functions. Since V4 limits the number of alerting functions, it also limits alerting
files to $K_A$. The first guarantee is a worst-case bound that holds before the rule ever runs on $B_{\text{snap}}$, and the second is measured on $B_{\text{snap}}$. The split stands in for code the rules were not chosen on, such as code written later (\S\ref{sec:eval-bound}).

\parhead{A worst-case bound}
For a \emph{fixed} rule, the split is random, so few alerts on $A$ make many alerts on $B_{\text{snap}}$ unlikely. The
rule, however, is not fixed in advance. V4 is checked during the search, and the returned rules depend on $A$.
The bound must therefore hold for every rule the search \emph{could} return. Let $\mathcal{R}_s$ be all rules of the seed, with any non-empty subset of $\mathcal{A}_\vuln$ as positives and either $N^\star$ or any subset of $N_{\text{fix}}$ as negatives. It contains every rule of the search and the engine's rule. A plain
union bound over $\mathcal{R}_s$ costs $\ln|\mathcal{R}_s|$, which is huge, so we instead give small rules more weight,
as in Occam bounds~\cite{blumer1987,langford2005}. Let a rule's positive part be a set of $m$ of the $n_\vuln=|\mathcal{A}_\vuln|$ atoms of $\vuln$ (atom and level). Before $A$ is read, the rule receives the weight $\pi(r)=2^{-(m+1)}\binom{n_\vuln}{m}^{-1}2^{-|N_{\text{fix}}|}$. These
weights sum to at most one over $\mathcal{R}_s$.
\begin{theorem}[Held-out alert bound]\label{thm:bound}
With probability at least $1-\delta$ over the split, simultaneously for every rule $r\in\mathcal{R}_s$ that alerts in at most
$K_A$ files of half $A$, the number $u_B$ of files of $B_{\text{snap}}$ in which it alerts satisfies
\begin{align*}
  u_B &\le b_r,\\ b_r&=\min\bigl\{b\in\mathbb{N} : \Pr[\mathrm{Bin}(b{+}K_A{+}1,\tfrac12)\le K_A]\le e^{-\Lambda_r}\bigr\}\\
  &\le \bigl\lceil K_A - 1 + \Lambda_r + \sqrt{\Lambda_r^2 + 4\Lambda_r K_A}\,\bigr\rceil,\\
  \Lambda_r&=\ln\frac{1}{\pi(r)\,\delta}.
\end{align*}
\end{theorem}
The probability is over the split of one seed's snapshot, so $\delta$ is per seed, and Figure~\ref{fig:stage3}(3)
computes the bound for one rule of the running fix. For each rule, the proof (Appendix~\ref{app:proofs}) bounds the
chance that a fair split puts at most $K_A$ of its alerting files in $A$ but more than $b_r$ in $B_{\text{snap}}$. It then sums over $\mathcal{R}_s$ with the weights $\pi$. It needs no model of the code and holds for any matcher that
decides each file on its own, including a real analyzer. With equal weights, it becomes $\Lambda=\ln(|\mathcal{R}_s|/\delta)$, about \BNDlambda, which allows up to \BNDpred\ alerting files
for the median rule. The size weights make the bound useful because deployed rules are small. Three quarters of them
(1{,}257 of the 1{,}678 deployed test rules) keep a single positive atom. Selecting rules within $\mathcal{R}_s$ after seeing $B_{\text{snap}}$ keeps the theorem valid, but revising the language does not. Our language was revised after seeing $B_{\text{snap}}$ of C, so the theorem holds exactly on the salted re-split of Appendix~\ref{app:eval} and on the two hold-outs, and approximately on C. It covers the rules in
$\mathcal{R}_s$, whereas the certificate below also covers proposer rules (\S\ref{sec:proposers}).

\parhead{A hold-out certificate}
The second guarantee also covers rules from other sources. Since no step of the pipeline reads $B_{\text{snap}}$, the
rule returned by a frozen design is a function of $A$, the seed and the background corpus only. Some files
of $B_{\text{snap}}$ may also be related to these inputs, because $C_{\text{bg}}$ is drawn from files of the same project.
We therefore certify on $B'\subseteq B_{\text{snap}}$, the $n_{B'}$ files that hold no function of the seed or of $C_{\text{bg}}$. We write $u_{B'}$ for the number of files of $B'$ in which a rule $r$ alerts. Theorem~\ref{thm:bound} fixes the files and randomizes only the split. Proposition~\ref{prop:cert} instead assumes, as hold-out validation does, that the files of $B'$ are independent draws from a
distribution $\mathcal{D}$, independent of $A$, the seed and $C_{\text{bg}}$. Then $u_{B'}\sim\mathrm{Bin}(n_{B'},p_r)$,
where $p_r$ is the probability that $r$ alerts somewhere in a file drawn from $\mathcal{D}$.
\begin{proposition}[Hold-out certificate]\label{prop:cert}
Let $r$ be a function of $A$, the seed and $C_{\text{bg}}$ only. If, given these inputs and $n_{B'}$, the files of $B'$
are i.i.d.\ draws from $\mathcal{D}$, then with probability at least $1-\delta$ over these draws, $p_r\le\bar p_\delta(u_{B'},n_{B'})$, the
one-sided Clopper--Pearson upper bound for $u_{B'}$ alerting files among $n_{B'}$.
\end{proposition}
Figure~\ref{fig:stage3}(4) shows the certificate for the same rule. As in the test-set bound~\cite{langford2005}, each certificate holds with
probability $1-\delta$ on its own, with no union bound, because the rule was fixed before $B_{\text{snap}}$ was read. The same holds for the union of a fix's rules and for any rule fixed before that point, whether written by hand or by a model. For a model-written rule, independence also assumes that the model never saw $B_{\text{snap}}$'s files
during pretraining, which public projects cannot ensure. The certificate bounds how often a rule fires, while \S\ref{sec:eval-wild} audits how often its alerts are
real. For a rule with no alert on $B'$, the certificate equals the zero-alert floor $1-\delta^{1/n_{B'}}\approx 3/n_{B'}$.
This floor is \CERTmed\ alerting files per thousand at the median snapshot, and larger snapshots certify such rules lower. Both tiers inherit both guarantees.

%% file: sections/proposers.tex
\section{Proposers Behind the Verifier}
\label{sec:proposers}

Any proposer of candidate rules can be placed in front of the verifier, and a proposal is accepted only if it
passes V1--V4. Since proposed rules need not belong to the lattice, they receive the hold-out certificate
(Proposition~\ref{prop:cert}) but not Theorem~\ref{thm:bound}. We use two kinds of proposers. \emph{A frontier model}, Claude Opus~5.5 (\texttt{claude-opus-5-5}), receives the numbered vulnerable and fixed functions together with the four
properties that V1--V4 check. It writes twelve rules per fix in the backend's rule language, each based on a different part of the code.
This matches the twelve rules our enumeration deploys, and unparsable rules count as failures. We also fine-tune two \emph{open models}, Qwen2.5-Coder 7B
and 14B, each trained with LoRA for two rounds on its own proposals that pass V1--V3 on the development seeds. Each round samples 16 proposals per
development seed and trains on those that pass (settings in the artifact), so the
verifier is the only training signal. At inference, each open
model proposes $k{=}16$ rules per seed, and the verifier picks among those that pass, preferring the fewest alerts.

%% file: sections/eval.tex
\section{Evaluation}
\label{sec:eval}

We answer five questions, RQ1 to RQ5, each stated in the heading of its subsection, and evaluate porting the fix to what the rules find in Appendix~\ref{app:eval}.

\subsection{Setup}
\label{sec:eval-setup}
\parhead{Benchmark} Public fix datasets such as Big-Vul~\cite{fan2020bigvul}, CVEfixes~\cite{bhandari2021cvefixes} and PrimeVul~\cite{ding2025primevul} pair a vulnerable function with its fix but do not record where else the flaw recurs. We therefore apply their collection method to the Git histories of 18 C projects, 16 of which yield seeds, and add the recurrences (Appendix~\ref{app:bench}). As in these datasets, every seed comes from a commit whose message names a CVE, so it is a disclosed security fix. Prior-release seeds follow PrimeVul's single-function rule. The benchmark has 426 seeds from 16 of the projects, led by OpenSSL (216), FFmpeg, libxml2, tcpdump, curl and JasPer. 

The ground truth of a seed is the set of \emph{recurrences} of its flaw, collected mechanically from commit metadata and
release history, with no manual or model labelling. \emph{Sibling} recurrences are the other functions that the same fix
commit patched in a similar way, which the synthesizer never sees.
\emph{Prior-release} recurrences are the vulnerable versions of the seed function in releases that never received the fix. As in V-SZZ~\cite{bao2022vszz} and He et al.~\cite{he2024affected}, they are identified from the fix patch itself. A prior version is vulnerable if it holds every line the fix removed and not every line it added. \S\ref{sec:discussion} reports our audit of all test siblings and an automatic check of every prior-release recurrence. Both labels come from the fix, as the rules do, so we also report siblings that look unlike $\vuln$ (\S\ref{sec:eval-main}).

A hash of the fix commit splits the seeds into a development half (215), which also provides the self-training data, and
a test half (211). Each seed has recurrences of one kind, siblings for 69 test seeds and prior releases for 142. Recall pools the positives of each kind and averages the two kinds equally. The 57 positives of the 20 test seeds without any deployed rule count as missed, and every method is scored on the same seeds. We call a gain \emph{significant} when its 95\% bootstrap interval over seeds excludes zero, and we also resample projects where a few projects dominate. The artifact lists every interval. Each snapshot is split by file into $A$ and $B_{\text{snap}}$ (written $B$ in figures) as in \S\ref{sec:bound}, and no step of the pipeline reads $B_{\text{snap}}$. We
fixed $K_A$ and $K$ before computing any number on $B_{\text{snap}}$. We monitored the test seeds and the $B_{\text{snap}}$ alerts of earlier designs while choosing later ones. A re-split after freezing the design gives the same picture (Appendix~\ref{app:eval}). Our clean hold-outs are the C++ benchmark and the later C fixes of \S\ref{sec:eval-transfer}, both built afterwards and evaluated once.  

\parhead{Configurations} We implemented \toolname{} on Semgrep, the backend for all numbers unless noted, and on Coccinelle (\S\ref{sec:eval-transfer}). A configuration starts from a base, and each option ``+~X'' (indented in the tables) adds its rules, so a function is flagged if either flags it.
\begin{itemize}[leftmargin=1.2em,itemsep=0pt,topsep=1pt]
  \item \emph{Engine} (base) runs one greedy climb per fix from every atom of $\vuln$ at its lowest level and adds $N^\star$ only while the positives still match $\fix$. Steps are checked against V1--V3 ($K{=}5$), and V4 filters the final rule.
  \item \emph{+ enumerated rules} adds the top $k{=}12$ maximal feasible rules of at most two atoms over faithful levels, ranked by relation to the fix, with V4 inside the test (Algorithm~\ref{alg:enum}). Engine + enumerated rules is the model-free \toolname{}, called \emph{search}. Unless noted, numbers refer to search on the test half.
  \item \emph{+ near-clone search} adds the functions that the near-clone search baseline (below) flags.
  \item \emph{+ Claude~$\times12$} adds twelve rules per fix written by \texttt{claude-opus-5-5} (\S\ref{sec:proposers}, queried in October 2026). \emph{+ Claude~$\times1$} adds one rule with one repair guided by the verifier. The prompt, developed on dev seeds, is in the artifact. \emph{+ self-trained 7B+14B} adds the rules of two Qwen2.5-Coder models trained only on the verifier's feedback.
\end{itemize}
Proposed rules must pass V1--V4. \emph{Claude~$\times12$} alone deploys Claude's rules without the engine, and two verifier ablations deploy them with \emph{no verifier} or \emph{fix pair only} (V1--V2, KNighter's validation without its refinement).

\parhead{Baselines} We compare with published detectors that find other instances of a known flaw, run from their official releases.
\begin{itemize}[leftmargin=1.2em,itemsep=0pt,topsep=1pt]
  \item \textsc{Vuddy}~\cite{kim2017vuddy} hashes whole functions (reimplemented for C++ and $B_{\text{snap}}$). \textsc{ReDeBug}~\cite{jang2012redebug} finds unpatched copies of the patch's context and deleted lines (its public release, ported to Python 3).
  \item \textsc{Movery}~\cite{woo2022movery} matches patch-presence signatures from its own database (33 of our seeds), and \textsc{Fire}~\cite{feng2024fire} finds the same function in prior releases. We test both on the corpora they target. KNighter~\cite{knighter2025} and QLCoder~\cite{wang2026qlcoder} have a model write a checker from a patch (\S\ref{sec:eval-transfer}).
  \item As a supplementary reference, our own \emph{near-clone search} takes the criterion these detectors share without their hashing or exact-match restrictions. It flags every function whose token Jaccard similarity to $\vuln$ is at least 0.5 and higher than to $\fix$, with the threshold tuned on the development fixes. It serves as an idealized upper bound for similarity, and Appendix~\ref{app:nc} compares it in detail.
\end{itemize}

\subsection{RQ1: Do the rules find recurrences that baselines miss?}
\label{sec:eval-main}
\runin{Without a model.} Table~\ref{tab:main} gives the main results. The engine alone, one greedy climb per fix, finds \RECengine. Enumeration lifts this to \RECsearch, a significant gain of $+0.208$. The cost is more alerts on fixed versions (12 against 4) and a drop in precision from 0.85 to
0.63. \textsc{Vuddy}'s hashes recover \RECvuddy. \textsc{ReDeBug} recovers 0.394 at precision 1.00 with 0.01 held-out alerts per fix, because it needs the patch's
context lines verbatim, and search finds $+0.337$ more (significant also by project). Search pays for this with 3.30 held-out alerts per fix, and with only its top 3 rules it gives 0.714 at 1.03. The idealized near-clone search recovers 0.618 at 0.26 held-out alerts. Search + near-clone search reaches 0.820, as much as engine + Claude~$\times12$ (0.823). On prior releases, search finds a significant $+0.145$ more than \textsc{Fire}, though at lower precision (F1 0.75 against 0.84, Appendix~\ref{app:eval}).

\runin{Without twins.} Projects often commit one fix to several release branches. So 97 test seeds have a \emph{twin} in the development half, a seed whose vulnerable function is nearly the same (token Jaccard ${\ge}0.9$). On the other 114 test fixes, search recalls 0.664, against
0.386 for \textsc{ReDeBug}, a significant $+0.278$ (Appendix~\ref{app:nc} for the near-clone search).

\runin{Proposers behind the verifier.} Since the verifier accepts rules from any source, we also deploy Claude~$\times12$. With no verifier, its rules recover 0.880 at precision 0.56,
but they hit the fixed versions 29 times and raise 8.55 alerts per fix on the held-out half. Behind the full
verifier (V1--V4), the rules recover 0.804 at precision 0.83, with 7 fixed-version hits and 0.94 held-out alerts. Engine + Claude~$\times12$ reaches 0.823, a significant $+0.092$ over search at equal budget (dev $+0.084$). Claude~$\times1$ and the self-trained 7B+14B behave the same way (Table~\ref{tab:main}). A frontier model thus reaches more recurrences than our search once the test filters its rules. Adding the enumerated rules to engine + Claude~$\times12$ raises recall from 0.823 to 0.837, a gain whose interval touches zero, and lowers precision to 0.61. Because the model may have seen these public fixes, \S\ref{sec:eval-transfer} also tests CVEs published after its training-data cutoff.

\begin{table}[t]\centering\footnotesize
\caption{Results on the C benchmark. Test (Dev): mean of sibling and prior-release recall on the test (development)
seeds. Loc.\ prec.: local precision, recurrence hits over hits on recurrences, their fixed versions and the other functions of their files. It ignores held-out alerts (\S\ref{sec:eval-wild}).
Fixed: hits on fixed versions (summed). $B_{\text{snap}}$: alerting functions per fix on the held-out half (for
\textsc{Vuddy} and the near-clone search, those its criterion flags). Bold: best test recall behind V1--V4 in each block.
Bottom: proposers, behind V1--V4 unless marked.}
\label{tab:main}
\setlength{\tabcolsep}{3pt}
\begin{tabular}{lcccccc}
\toprule
Method & Dev & Test & Sib / Prior & Loc.\ prec. & Fixed & $B_{\text{snap}}$ \\
\midrule
\textsc{Vuddy} (official)                    & 0.058 & \RECvuddy & 0.044 / 0.039 & 1.00 & 0 & 0.00 \\
\textsc{ReDeBug} (official)                  & 0.391 & 0.394 & 0.159 / 0.629 & 1.00 & 0 & 0.01 \\
Near-clone search (Jaccard ${\ge}0.5$, tuned on dev)    & 0.626 & 0.618 & 0.469 / 0.766 & 0.97 & 2 & 0.26 \\
Engine (one climb per fix)          & \RECengineDev & \RECengine & 0.398 / 0.647 & 0.85 & 4 & 0.27 \\
\quad + enumerated rules ($k{=}12$), i.e., search (\toolname{}) & \RECsearchDev & \textbf{\RECsearch} & 0.584 / 0.878 & 0.63 & 12 & 3.30 \\
\qquad + near-clone search                 & 0.825 & 0.820 & 0.708 / 0.931 & 0.65 & 14 & 3.50 \\
\midrule
Claude $\times12$, \emph{no verifier}        & 0.853 & 0.880 & 0.796 / 0.963 & 0.56 & 29 & 8.55 \\
Claude $\times12$, \emph{fix pair only} (V1--V2) & 0.831 & 0.875 & 0.788 / 0.963 & 0.62 & 8 & 7.78 \\
Claude $\times12$                            & 0.798 & 0.804 & 0.655 / 0.954 & 0.83 & 7 & 0.94 \\
Engine + Claude $\times12$                   & 0.817 & 0.823 & 0.681 / 0.965 & 0.78 & 8 & 1.16 \\
\quad + enumerated rules                         & 0.855 & \textbf{0.837} & 0.699 / 0.974 & 0.61 & 16 & 4.10 \\
Engine + Claude $\times1$                    & \RECclaudeDev & \RECclaude & 0.575 / 0.924 & 0.87 & 4 & 0.38 \\
Engine + self-trained 7B+14B                 & 0.665 & 0.721 & 0.522 / 0.920 & 0.89 & 4 & 0.28 \\
\quad + enumerated rules                         & \RECselftrainDev & \RECselftrain & 0.628 / 0.950 & 0.65 & 12 & 3.32 \\
\bottomrule
\end{tabular}
\end{table}

\parhead{Which recurrences, and how hard} Most recurrences are easy. Of the 652 test positives, 458 are prior releases
whose tokens overlap the seed's by more than 90\%. Table~\ref{tab:strat} stratifies them by type and similarity, and
the rules beat \textsc{Vuddy}'s hashes in every stratum. Enumeration helps most where recurrences have changed, adding
$+0.33$ over the engine on prior releases that are not near-clones and $+0.24$ on similar siblings. The near-clone
search is better on similar siblings (0.765 against 0.632). It finds almost none of the dissimilar ones (0.022),
which its threshold excludes, and \textsc{ReDeBug} finds 0.111 of them. On these 45 siblings ($J\le0.5$), the rules find 0.511 (engine 0.400). This is significantly more than the near-clone search, also by project. On the 39 that our audit confirms as real fixes, they find 0.513 against 0.026 for the near-clone search. A frontier model behind the same verifier finds no more.

\rqanswer{1}{From one fix and without any model, \toolname{} finds 0.731 of the test recurrences at 3.3 held-out alerts per fix. \textsc{ReDeBug} finds 0.394 and \textsc{Vuddy} 0.042. On siblings that look different from the seed, it finds 0.511, while no clone detector exceeds 0.111 and an idealized near-clone search finds 0.022. Over all recurrences, the two together find 0.820. Behind the same acceptance test, a frontier model's held-out alerts fall from 8.6 to 0.9 per fix, and it keeps 0.804 recall.}

\subsection{RQ2: Does this hold on clean hold-outs and for other tools?}
\label{sec:eval-transfer}
\begin{table}[t]\centering\footnotesize\renewcommand{\arraystretch}{0.8}
\caption{The two clean hold-outs (406 C++ fixes; 154 C fixes of CVEs from July 1, 2026), evaluated once. Columns as in Table~\ref{tab:main}. Fix pair only: rules checked with V1--V2 only. Bold: \toolname{}.}
\label{tab:cpp}\label{tab:later}
\setlength{\tabcolsep}{1.5pt}
\begin{tabular}{lcccccc}
\toprule
 & \multicolumn{3}{c}{C++} & \multicolumn{3}{c}{Later C} \\
\cmidrule(lr){2-4}\cmidrule(lr){5-7}
Method & Rec. & Prec. & $B_{\text{snap}}$ & Rec. & Prec. & $B_{\text{snap}}$ \\
\midrule
\textsc{Vuddy} (reimpl.)        & 0.044 & 0.91 & 0.01 & 0.014 & 1.00 & 0.06 \\
\textsc{ReDeBug}        & 0.304 & 0.97 & 0.02 & 0.324 & 0.96 & 0.13 \\
Near-clone search ${\ge}0.5$              & 0.598 & 0.80 & 0.59 & 0.640 & 0.89 & 0.62 \\
Engine                  & 0.283 & 0.57 & 0.32 & 0.435 & 0.87 & 0.17 \\
\quad + enumerated rules, $k{=}1$                      & 0.586 & 0.54 & 1.13 & 0.671 & 0.87 & 0.68 \\
\quad + enumerated rules, $k{=}3$                      & 0.715 & 0.37 & 2.21 & 0.718 & 0.70 & 1.75 \\
\quad + enumerated rules, fix pair only        & 0.778 & 0.05 & 20.9 & 0.745 & 0.19 & 14.2 \\
\quad + enumerated rules (search)          & \textbf{0.770} & 0.19 & 6.0 & \textbf{0.745} & 0.44 & 5.7 \\
\qquad + near-clone search  & 0.871 & 0.21 & 6.54 & 0.825 & 0.46 & 6.29 \\
Claude $\times12$, no verifier & 0.771 & 0.26 & 11.8 & 0.856 & 0.08 & 29.5 \\
Claude $\times12$ & 0.745 & 0.53 & 1.62 & 0.834 & 0.78 & 1.94 \\
\bottomrule
\end{tabular}
\end{table}
\parhead{C++} Table~\ref{tab:cpp} gives both clean hold-outs. Only the grammar, the language tag and the background corpus change, and all thresholds stay frozen on C. Both hold-outs hash project-relative paths, so on the files they share with C their split agrees with that of C for only 50.3\%, as by chance. On 406 C++ fixes (315 CVEs, 36 projects, Appendix~\ref{app:eval}), search recalls 0.770, against 0.304 for \textsc{ReDeBug}, 0.044 for \textsc{Vuddy} and 0.283 for the engine. Behind V1--V4, Claude~$\times12$ recalls 0.745, slightly below search, and the verifier cuts its held-out alerts from 11.8 to 1.62 per fix. Search + near-clone search reaches 0.871. All 3{,}184 deployed rules stay within their bound. Precision is 0.19, against 0.63 on C, and the C++ evaluation corpora hold more unrelated functions.

\parhead{Later C fixes} After freezing the design, we also collected every fix of a CVE published and committed from
July 1, 2026 and absent from the benchmark. This gave 154 seeds from 19
projects, 9 of them new. Evaluated once, search recalls 0.745 against 0.324 for \textsc{ReDeBug}, and search + near-clone search reaches 0.825. The engine recalls 0.435 (significantly less by project), and all 1{,}279 deployed rules stay within their bound. These CVEs
postdate the model's training-data cutoff~\cite{anthropic2026models}. Its lead over search behind V1--V4 persists ($+0.088$ against $+0.073$ on C), though by project it is not significant there (Appendix~\ref{app:memo}).

\begin{table}[t]\centering\footnotesize\renewcommand{\arraystretch}{0.8}
\caption{Checker generators that use a language model (\S\ref{sec:eval-transfer}). Top: 60 later C fixes, columns as in Table~\ref{tab:main}. Bottom: KNighter's 61 Linux commits that receive a checker or a rule, by flaw class.}
\label{tab:llm}
\setlength{\tabcolsep}{3pt}
\begin{tabular}{lccc}
\toprule
QLCoder comparison & Rec. & Loc.\ prec. & $B_{\text{snap}}$ \\
\midrule
QLCoder, all queries (own test) & 0.468 & 0.85 & 14.1 \\
QLCoder, behind V1--V4 & 0.314 & 0.95 & 0.10 \\
Search (\toolname{}) & \textbf{0.772} & 0.44 & 4.72 \\
\midrule
KNighter comparison & Bounds, API & Lifetime, flow & Other \\
 & (25) & (30) & (6) \\
\midrule
KNighter (own criterion, 39) & 14 & \textbf{20} & 5 \\
Search, V1--V4 (38) & \textbf{20} & 13 & 5 \\
\bottomrule
\end{tabular}
\end{table}

\parhead{KNighter's commits} KNighter~\cite{knighter2025} provides 61 Linux commits, and we use half of Linux v6.13 as the snapshot. Search yields a rule passing V1--V4 for 38 of them, and KNighter reports 39 valid checkers under its own criterion (Table~\ref{tab:llm}). Search covers more bounds and API misuse commits and fewer lifetime and data-flow ones.

\parhead{QLCoder} We ported QLCoder~\cite{wang2026qlcoder} to C (Appendix~\ref{app:qlc}) and ran it with Claude Sonnet 4.5, the strongest model its release supports, on 60 later C fixes (Table~\ref{tab:llm}). Its queries pass its own test on all 60, but only 26 pass V1--V4. Search finds $+0.458$ more than QLCoder behind the test and $+0.304$ more than all its queries (by project, only the former is significant). QLCoder spends a median of 1.0 hour per fix, and search 48\,s end to end, mostly in Semgrep (Appendix~\ref{app:qlc}).

\parhead{Cross-backend} Across all 426 seeds, 3{,}616 rules pass V1--V3 on Semgrep before V4. Of these, 59\% pass V1--V2 unchanged on Coccinelle, with similar recall where a rule verifies on both (Appendix~\ref{app:eval}). V3/V4 and the guarantees are Semgrep-only.

\rqanswer{2}{On 560 fixes collected after the design was frozen and evaluated once, \toolname{} finds 0.770 (C++) and 0.745 (later C). \textsc{ReDeBug} finds 0.304 and 0.324, and \toolname{} with the near-clone search finds 0.871 and 0.825. Without a model, its rules cover 38 of KNighter's 61 Linux commits. On 60 later C fixes, they recall 0.772, where QLCoder's queries recall 0.468, or 0.314 behind the same test.}

\subsection{RQ3: Are alerts on unseen code controlled?}
\label{sec:eval-bound}
\begin{figure*}[t]\centering\includegraphics[width=\textwidth]{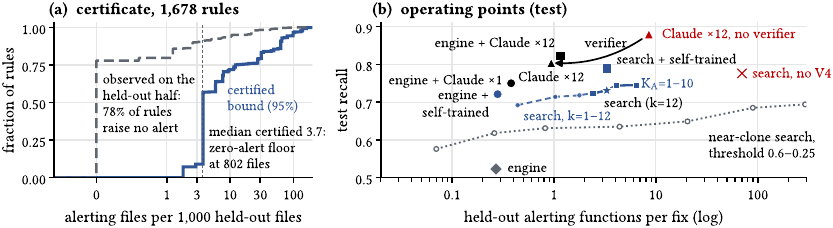}
\Description{Two plots: the hold-out certificate against observed alerts for 1,678 rules, and recall against held-out alerts for search and model proposers.}
\caption{(a) Hold-out certificate for the \BNDrules\ rules that pass V1--V4 on the \BNDseeds\ test seeds with a
rule, computed as in Proposition~\ref{prop:cert} but on all of $B_{\text{snap}}$. (b) Test recall against held-out alerts per fix. Blue: search and self-trained models. Black: with Claude. Red: no verifier, no V4. Dotted: the near-clone search as its threshold falls from 0.6 to 0.25. \textsc{Vuddy} has no held-out alert and is off the scale. The arrow is the verifier on Claude~$\times12$.}
\label{fig:bound}\end{figure*}
We evaluate both guarantees ($\delta{=}0.05$) on the \BNDrules\ enumerated rules that V1--V4 accept for \BNDseeds\ test seeds (17 more have only the engine's rule). We score them on the held-out half $B_{\text{snap}}$ (median 802
files), with files as the unit. The median of $\Lambda_r$ is \BNDoccLam. With probability 0.95 over the split, every rule of a seed stays within its bound, whose median is \BNDocc\ held-out files
(p90 33). The bound counts files per rule, the tables functions per fix. All \BNDrules\ rules stay within it. The bound is loose. The rules alert
in \BNDobs\ held-out files on average and in at most 10, so a deployer relies on the hold-out
certificate, which measures the rate directly (Figure~\ref{fig:bound}a). \ZEROB\ of the rules raise no alert on the held-out half. Their certified rate is the zero-alert floor
(\CERTmed\ per thousand files at the median snapshot, lower for a larger snapshot). Overall, 90\% are certified at most
\CERTpninety\ per thousand. Since designs were chosen after seeing $B_{\text{snap}}$, these figures are estimates on C. On the frozen C++ and later C hold-outs, they hold as stated, with medians of 9.1 and 7.8 per thousand files
(bounds 24 and 25).
On $B'$ (97.8\% of the files), the set that Proposition~\ref{prop:cert} uses, the median estimate on C is 3.81 per thousand, and 8.0 for the union of a fix's rules (Appendix~\ref{app:eval}).

\runin{Code written later.} We ran the deployed test rules frozen on the 6{,}572 functions added or changed in 12 projects in the month after each snapshot. Of the 1{,}644 rules of these projects (the engine's included), 94\% raise no alert, and none exceeds its certificate in a binomial test at 0.05 (Appendix~\ref{app:eval}).

\parhead{Project alert limit and tiers}
\label{sec:eval-fp}
Without V4, search checks its rules with V1--V3 only. Held-out alerts on $B_{\text{snap}}$ then rise to \VfourOff\ functions per test fix, against \VfourOn\
with V4, about \VfourX\ times as many. Precision falls from 0.63 to 0.06, while V4 costs $0.045$ recall
(\VfourRecOn\ against \VfourRecOff). Sweeping $K_A\in\{1,3,5,10\}$ after fixing $K_A{=}3$ gives recall 0.723--0.745 at
2.41--6.45 held-out alerts per fix (Figure~\ref{fig:bound}b).

The strict tier (all fix-added negatives) reaches 0.705 against the permissive tier's 0.731. On the fixed versions of the test recurrences, the strict tier fires 7 times and the permissive tier 12 times. V2 checks only $\fix$, so a rule can still fire on a recurrence fixed with other code.

\rqanswer{3}{Every rule of the search comes with a bound before it runs. All 1{,}678 deployed test rules stay within it, as do all 1{,}689 under a fresh split. On the half of each project that synthesis never saw, \ZEROB\ of the rules raise no alert. On $B'$, the median certificate is 3.81 alerting files per thousand, an estimate on C. On code written after the snapshot, no rule exceeds its certificate significantly. Without V4, held-out alerts are about \VfourX\ times as many.}

\subsection{RQ4: What do the design choices contribute, and what limits recall?}
\label{sec:eval-lattice}\label{sec:eval-cost}
\parhead{Enumerate or climb, and cost} We deploy the maximal rules ranked by relation to the fix. They find more recurrences than
twelve greedy climbs (three step orders, four level limits) with about as many rules (Table~\ref{tab:lattice}; \RECsearch\ against 0.678, a significant $+0.053$, dev $+0.079$). Ranking by generality alone deploys single atoms far from the flaw. For $k\le6$, the relevance order beats it on both the development and the test fixes, with fewer alerts ($+0.067$ at $k{=}1$; we designed the order with all fixes in view). Listing the small rules takes only a median of 8.3k
feasibility checks per seed, and 15\,s for all 426 seeds on 64 cores in the reference semantics.

\parhead{What limits recall}
\label{sec:eval-proposers}
\begin{figure*}[t]\centering\includegraphics[width=\textwidth]{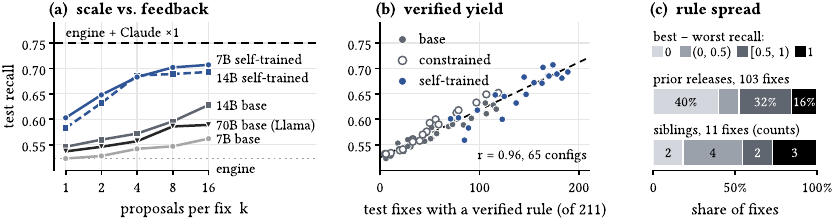}
\Description{Recall of the engine plus different proposers behind the same verifier, by model size and number of proposals.}
\caption{Proposers in front of the same verifier, test seeds (recall of engine + proposer). (a) Larger base
models gain little (dashed lines: engine and engine + Claude~$\times1$). (b) Over 65
configurations (13 models, each base, constrained to JSON output or self-trained; $k\in\{1,2,4,8,16\}$), recall is almost a linear
function of how many test fixes receive a verified rule. (c) Spread between the best and the worst rule's recall, for
test fixes with at least three recurrences and two feasible rules from any source.}
\label{fig:proposers}\end{figure*}
We put open-weight models from 7B to 70B in front of the verifier and sample $k$ proposals per fix. We compare them with
the same models fine-tuned on their own V1--V3-passing proposals on development seeds
(Figure~\ref{fig:proposers}). At $k{=}16$, base Qwen 7B and 14B and Llama 70B add only 0.039,
0.105 and 0.066 over the engine. The self-trained 7B adds 0.184, more than any base model at any budget, and three training runs agree (search + self-trained 7B+14B reaches \RECreplicate). The gain
holds on fixes committed after the model's release (a significant $+0.072$ over search alone). Across the 65 proposer configurations, recall depends less on model size than on
\emph{verified yield}. This is the number of test fixes for which the proposer produces any accepted rule (descriptive $r=0.96$ over related configurations, Figure~\ref{fig:proposers}b). Self-training raises it from 51 to 174
of 211. The best and worst rule of a seed differ in recall by a median of 0.40
(Figure~\ref{fig:proposers}c).

\runin{Language or selection.} By Theorem~\ref{thm:ceiling}, computed with one verifier call per recurrence, rules of
any size with the negative $n^\star$ reach 0.856 of the test recurrences (dev 0.856). Three atoms reach it, two 0.842, and the twelve deployed rules 0.807 in the same semantics. Most of the gap to the deployed 0.731 arises in
Semgrep (\S\ref{sec:fidelity}). Of the 50 test recurrences beyond the ceiling, 21 share no faithful atom with $\vuln$. Another 25 need a rule that raises too many
alerts (without the alert limit the ceiling would be 0.922). The last 4 contain $n^\star$, which a rule with another fix-added negative could reach. Below the ceiling, both rule selection and the backend limit recall. Three model-guided selections (by model-chosen atoms, model-written variant fix pairs, or both) never beat the relevance order on both halves at matched held-out alerts.

\rqanswer{4}{Exact enumeration of the maximal rules is the main source of recall, adding 0.208 over a single greedy climb. The rule language could reach 0.856 of the test recurrences, and the twelve deployed rules reach 0.731. The verifier's feedback alone also trains a 7B model into a useful proposer, adding 0.184 recall.}

\subsection{RQ5: Which known fixes are missing in the wild, and do the rules flag the copies?}
\label{sec:eval-wild}
We ran every deployed rule over the default branch of the 14{,}987 most-starred C and C++ repositories on GitHub. These are 2{,}182 distinct rules on
353 seeds (Algorithm~\ref{alg:enum}, V1--V4 in Semgrep, development and test fixes). We added the 17 upstream repositories of the benchmark's snapshots (its 16 seed projects and LibRaw). Of these, 14{,}795 could be scanned. Rules run as is outside their project fire widely (Appendix~\ref{app:eval}), and a deployer would first re-run V4. We thus ask a narrower question with a stricter similarity test that ignores function names. A function is a \emph{patch-absent copy} of a seed if it is closer (token Jaccard ${\ge}0.7$) to the seed's
vulnerable than to its fixed version. It must also lack the fix-added atoms and lie outside test code and the seed's upstream.

\begin{table}[t]\centering\footnotesize\renewcommand{\arraystretch}{0.8}
\caption{Known fixes missing in 14{,}795 popular C/C++ repositories (\S\ref{sec:eval-wild}).}
\label{tab:wild}
\setlength{\tabcolsep}{3pt}
\begin{tabular}{lr}
\toprule
Finding & Count \\
\midrule
Patch-absent copies of a benchmark fix (repositories) & 2{,}488 (183) \\
\quad renamed & 769 \\
(Repository, CVE) pairs, first scan (repositories) & 1{,}050 (139) \\
\quad still unpatched on the default branch & 521 (110) \\
\quad reported privately (Nov.~7, 2026) & 240 (67) \\
\qquad CVE rated high or critical (CVSS ${\ge}7.0$ / ${\ge}9.0$) & 125 / 25 \\
Copies flagged by rules (same name / renamed) & 81\% (84 / 73\%) \\
\bottomrule
\end{tabular}
\end{table}

\runin{Exposure.} Table~\ref{tab:wild} summarizes the scan. For same-name copies, an exact-line patch-presence test (as in \textsc{ReDeBug}~\cite{jang2012redebug} and \textsc{Movery}) and the CVE of the upstream fix decide exposure. A missing patch indicates only possible exposure, since a copy may be unreachable~\cite{feng2026convreach}. Of the 521 pairs still unpatched on the default branches, we privately reported the 240 in 67 repositories whose CVE names the affected code. We did not report the other 281, whose exposure is less certain (Appendix~\ref{sec:ethics}). The 240 reported pairs involve 32 CVEs. By their NVD CVSS v3 base scores, 125 pairs concern a high or critical CVE (7.0 or above), and 25 of them a critical one (9.0 or above). The most frequent CVE, rated 8.8, accounts for 30 pairs. Another 36 pairs concern older CVEs that have no v3 score. A score rates the upstream flaw. It says nothing about whether a particular copy is reachable.

\runin{What the rules add.} The deployed rules, which ignore function names, flag 81\% of the copies for fixes with a
deployed rule (Table~\ref{tab:wild}). The near-clone search flags all of them by construction.

\runin{Held-out alerts.} Of 100 audited held-out alerts, 89 match code unrelated to the seed's operation and 8 match the operation with an equivalent guard. Of the rest, 2 match the operation unguarded and 1 matches a callee of the seed's guard. Counting every held-out alert as false, precision is 0.35 for search and 0.76
for the engine.

\rqanswer{5}{Our near-clone and patch-presence scan finds known fixes missing in 521 (repository, CVE) pairs in 110 popular repositories, and we privately reported 240 of them, 125 for high or critical CVEs. The deployed rules, which ignore function names, flag 81\% of the patch-absent copies of fixes with a rule.}

%% file: sections/related.tex
\section{Related Work}
\label{sec:related}

\parhead{Detecting recurring vulnerabilities} \textsc{Vuddy}~\cite{kim2017vuddy} hashes abstracted function bodies, and \textsc{Mvp}~\cite{xiao2020mvp} and
\textsc{Movery}~\cite{woo2022movery} build patch-presence signatures. \textsc{Fire}~\cite{feng2024fire} refines
signatures with a multi-stage filter and taint analysis. \textsc{V1scan}~\cite{woo2023v1scan} combines version- and
code-based classification, and \textsc{Tracer}~\cite{kang2022tracer} searches for similar taint traces. We omit \textsc{Mvp}, which has no public release, and \textsc{V1scan} and \textsc{Tracer}, which need component databases or built programs. Matching by similarity, they are precise on near-identical recurrences but miss more siblings that look different (\S\ref{sec:eval-main}; \textsc{Movery} is the exception on the 31 siblings of its seeds, Appendix~\ref{app:eval}).
\textsc{Chucky}~\cite{yamaguchi2013chucky}, \textsc{Crix}~\cite{lu2019crix} and taint-style pattern inference~\cite{yamaguchi2015taint} learn from many examples, while vulnerability extrapolation~\cite{yamaguchi2012extrapolation} and Seader~\cite{zhang2022seader} start from one flaw.

\parhead{Turning patches into checkers} Closest to us,
KNighter~\cite{knighter2025} prompts an LLM to write a Clang Static Analyzer checker from a Linux patch.
It validates the checker before and after the patch (our V1 and V2), and refines it until an LLM
triage finds few false positives, a heuristic V4. QLCoder~\cite{wang2026qlcoder} has an LLM agent write a CodeQL query from a CVE's patch under the fix-pair test, with no project alert limit or held-out guarantee. VulGenie~\cite{chen2026vulgenie} and DiffCode~\cite{paletov2018diffcode} extract API security rules from patches and from many code changes, respectively, Liu~et~al.~\cite{liu2026codechecker} draft checkers test-driven with an LLM, and
Wu~et~al.~\cite{wu2026onebug} learn recurring-bug patterns at scale. Learned detectors need no rules but degrade in practice~\cite{wang2025vultegra}, and their explanations often miss the vulnerable statements~\cite{han2024gead,cheng2024beyond}. None bounds the alerts of what it produces.

\parhead{Learning transformations from edits} spdiff~\cite{andersen2008spdiff} and \textsc{Spinfer}~\cite{serrano2020spinfer} infer Coccinelle semantic patches, and Refazer~\cite{rolim2017refazer} and Getafix~\cite{bader2019getafix} learn fix templates by anti-unification. They generalize the \emph{change}, whereas we generalize the \emph{code before the fix}. Systematic-edit tools~\cite{meng2011sydit,meng2013lase} and patch backporting~\cite{shariffdeen2021fixmorph,li2026portgpt} carry one edit to similar code or other releases.

\parhead{Synthesis from examples} Static analyses have been learned from
labeled programs~\cite{bielik2017learning} or synthesized as
Datalog from examples~\cite{si2018alps,raghothaman2020prosynth}. Closest in form,
RhoSynth~\cite{garg2022rhosynth} synthesizes rules with a positive and a negative pattern from clusters of before and after code, refined with labeled conforming code. Such mined rules run in production~\cite{bakereffendi2023mining}. \textsc{Alice}~\cite{sivaraman2019alice} generalizes one seed into a code-search query
by dropping atoms and abstracting names, then specializes it with labeled negatives. Our rules have the same two
parts, and we climb an order like \textsc{Alice}'s. We, however, start from one fix pair and use a project alert limit
in place of labels. Version spaces~\cite{mitchell1982} and syntax-guided synthesis~\cite{alur2013} search structured spaces, and our atom order is Plotkin's anti-unification order~\cite{plotkin1970}.

%% file: sections/discussion.tex
\section{Limitations}
\label{sec:discussion}

Rules see only syntax inside one function and cannot express a data flow such as
``\texttt{y = f(); use(y)} without \texttt{check(y)}''. Lifetime and data-flow flaws are our weakest class on KNighter's commits (\S\ref{sec:eval-transfer}).
Code fixed differently, or in the caller, can look unpatched, since negatives are the fix's literal text. Of all 113 test siblings, our audit (one author, model-assisted) finds 101 that fix the seed's flaw, on which the rules recover 0.604 against 0.465 for the near-clone search. None of the 539 test prior-release positives holds a line the fix added, and the 276 whose fix changed code hold the old lines. Both guarantees concern one snapshot's unseen half; on later code we test them empirically (\S\ref{sec:eval-bound}). Proposition~\ref{prop:cert} assumes i.i.d.\ files in $B'$, so near-duplicates across $A$ and $B'$ make the certificate optimistic.

%% file: sections/conclusion.tex
\section{Conclusion}
\label{sec:conclusion}
\toolname{} turns a fix and its project into an acceptance test whose rules can be listed and certified. Without a model, it finds 0.731 of recurrences, and behind the same test a frontier model's held-out alerts fall from 8.6 to 0.9 per fix. Its guarantees bound how often a rule fires on unseen code, and \S\ref{sec:eval-wild} audits how often its alerts are real.

%% file: sections/ai_use.tex
\section*{Use of Generative AI}
We evaluate language models as rule proposers in front of the verifier (\S\ref{sec:proposers}), namely
\texttt{claude-\allowbreak opus-5-5}, Qwen2.5-Coder 7B, 14B and 32B, Qwen3-Coder-30B-A3B and Llama-3.1-70B. The 7B and 14B models
are also self-trained on the verifier's feedback, Qwen2.5-Coder-32B also writes variant fix pairs whose labels are
checked by construction, and the QLCoder baseline runs its agent on \texttt{claude-sonnet-4-5}. No model labels the
benchmark's ground truth or serves as an oracle, and an author audited the ground truth with model-assisted reading
(\S\ref{sec:discussion}). The authors used Claude to help write code, run analyses, and draft and edit text, and they
ran, checked and revised all of it.

%% file: sections/data_availability.tex
\section*{Data Availability}
The artifact is available at \url{https://anonymous.4open.science/r/VulFix2Rule/}. It contains the framework, the benchmark, snapshots and corpora, every deployed rule with its verdicts and hits, the model outputs, the Lean~4 proofs, and one command that recomputes the main results from these data. The counts of the wild scan and of KNighter are recorded from their runs. Figure~\ref{fig:proposers}, the language ceiling, the Coccinelle results and the porting study are not recomputed by this command. Per-repository findings of the wild scan are withheld until the affected projects are fixed or their disclosure window has passed.

%% file: sections/ethics.tex
\section{Ethics Considerations}\label{sec:ethics}
No human subjects or user data are involved. We analyzed only public source code and executed none of it. The authors re-checked each patch-absent copy against the upstream fix. On November 7, 2026, they privately reported the 240 (repository, CVE) pairs to the maintainers of the 67 affected repositories, with the patch and a 90-day window, through a published
security contact where one exists. We did not report the other 281 pairs, whose CVE text does not name the affected code, to avoid unverified reports. The paper names no affected repository. Per-repository findings are released only
once fixed or past their window, and never for repositories we could not notify. All encoded flaws and fixes were public.

%% file: sections/appendix_proofs.tex
\section{Complete Proofs}
\label{app:proofs}
\runin{Preliminaries.} Fix a seed $(\vuln,\fix)$, corpora $C_{\text{bg}}$ and $A$ (finite sets of function occurrences), and integer budgets $K,K_A\ge0$.
``Statement'' includes branch conditions. $\alpha_\ell(s)$ is the form of $s$ at level $\ell$, possibly undefined at level~3. A function $f$
\emph{matches} an atom $(\ell,\varphi)$, made of a level $\ell$ and a form $\varphi$, if a statement $t$ of $f$ has $\alpha_\ell(t)=\varphi$. $\mathcal{A}_\vuln$ is the set of atoms $(\ell,\alpha_\ell(s))$ of $\vuln$ with $\alpha_\ell(s)$ defined, and $\mathcal{A}\subseteq\mathcal{A}_\vuln$ the faithful ones (\S\ref{sec:fidelity}); the proofs use only that each has the form $(\ell,\alpha_\ell(s))$ for a statement $s$ of $\vuln$. $N_{\text{fix}}$ is the set of level-1 atoms of $\fix$ that $\vuln$ does not match. $N^\star=\{n^\star\}$ for one atom $n^\star$ that $\fix$ matches and $\vuln$ does not, taken from $N_{\text{fix}}$ if $N_{\text{fix}}\neq\emptyset$ and otherwise at level~0, and $N^\star=\emptyset$ if there is none. A \emph{rule} is a pair $r=(P,N)$ with $\emptyset\neq P\subseteq\mathcal{A}$ and $N\subseteq N^\star\cup N_{\text{fix}}$, where $N=N^\star$ unless stated otherwise; $\sem{r}$ is the reference semantics of Definition~\ref{def:sem}, and $\mathcal{A}_p=\{a\in\mathcal{A} : p\text{ matches }a\}$ for a function $p$. $\mathrm{Feas}$ is the set of rules
satisfying V1 ($\vuln\in\sem{r}$), V2 ($\fix\notin\sem{r}$), V3 ($|\sem{r}\cap C_{\text{bg}}|\le K$) and V4
($|\sem{r}\cap A|\le K_A$). \emph{Level subsumption} (LS) states that if $\alpha_\ell(s)=\alpha_\ell(t)$ and $\alpha_{\ell'}(s)$ is defined, then $\alpha_{\ell'}(t)$ is defined and equals $\alpha_{\ell'}(s)$, for all $\ell\le\ell'$, every statement $s$ of $\vuln$ and every statement $t$. It
is not used in Theorem~\ref{thm:bound} and Proposition~\ref{prop:cert}, and is assumed elsewhere except where a proof says it is not used.

\runin{Generalization.} For atoms $a=(\ell,\alpha_\ell(s))$ and $a'=(\ell',\alpha_{\ell'}(s))$ of one statement $s$ of
$\vuln$ with $\ell\le\ell'$, write $a\le a'$. By LS, $a$ and $\ell'$ determine $a'$, so $\le$ is a partial order, the atoms
of $\mathcal{A}$ strictly above $a$ form a chain, whose least element, if any, is $a^+$, and ($\dagger$) every function that matches $a$ matches each $a'\ge a$.
A \emph{one-step generalization} of $(P,N)$ is $(P\setminus\{a\},N)$ with $a\in P$, $|P|\ge2$ (\emph{drop}), or
$((P\setminus\{a\})\cup\{a^+\},N)$ with $a\in P$ (\emph{raise}). The generalization order $\preceq$ is the
reflexive--transitive closure, with $r\preceq r'$ read ``$r$ is more specific''. It is a partial order, since a step lowers
$|P|$, or keeps it and raises the sum of levels. A feasible rule is
\emph{maximal} if no feasible $r'$ has $r\prec r'$. We write $r\lesssim r'$ if the two rules have the same negatives and
every positive atom of $r'$ is $\ge$ some positive atom of $r$. By induction on steps, $r\preceq r'$
implies $r\lesssim r'$, and by definition of $\lat$, $g\lat g'$ implies $r(g)\lesssim r(g')$ (also when
$P(g')=\emptyset$).

\runin{Held-out code.} The snapshot's files are split into $A$ and $B_{\text{snap}}$, each file falling into $A$
independently with probability $\tfrac12$; $\delta\in(0,1)$. $\mathcal{R}_s$ is the set of pairs $(P,N)$ with $P$ a non-empty subset of $\mathcal{A}_\vuln$, $n_\vuln=|\mathcal{A}_\vuln|$, and $N=N^\star$ or $N\subseteq N_{\text{fix}}$, and $\pi(P,N)=2^{-(m+1)}\binom{n_\vuln}{m}^{-1}2^{-|N_{\text{fix}}|}$ with $m=|P|$. $u_B$ counts the files of $B_{\text{snap}}$ in
which a rule alerts. $B'$ is the set of the $n_{B'}$ files of $B_{\text{snap}}$ holding no function of the seed or of
$C_{\text{bg}}$. $u_{B'}$ counts its alerting files. $p_r$ is the probability that a file drawn from $\mathcal{D}$
contains an alert of $r$. Results marked \emph{machine-checked} are proved in Lean~4 (\mbox{\texttt{VF2R/Core.lean}}) for an
arbitrary matching relation, with $\lesssim$ defined through the implication~($\dagger$) in place of $\le$. LS and the
steps from $\preceq$ and $\lat$ to $\lesssim$ are not formalized. Lean's order also allows fewer negatives.

\subsection{Monotonicity and downward closure}
\begin{restated}{Lemma~\ref{lem:mono} (Monotonicity)}
Assume level subsumption (\S\ref{sec:rulelang}). If $g\lat g'$ then $\sem{r(g)}\subseteq\sem{r(g')}$. Consequently
$|\sem{r(g)}\cap C|\le|\sem{r(g')}\cap C|$ for every corpus $C$, and $\vuln\in\sem{r(g)}$ for every $g$.
\end{restated}
\begin{proof}
We show $\sem{r}\subseteq\sem{r'}$ whenever $r=(P,N)\lesssim r'=(P',N)$, which covers $g\lat g'$ and
$r\preceq r'$. Let $f\in\sem{r}$ and $a'\in P'$. Some $a\in P$ has $a\le a'$, and $f$ matches $a$, so $f$ matches $a'$
by~($\dagger$). The negatives coincide, so $f\in\sem{r'}$. Intersecting with $C$ gives the
cardinality claim. Each positive atom of $r(g)$ is $(\ell,\alpha_\ell(s_i))$ for a statement $s_i$ of $\vuln$,
which $\vuln$ matches through $s_i$, and $\vuln$ matches no atom of $N^\star$ by definition of $n^\star$ (vacuously if $N^\star=\emptyset$); hence $\vuln\in\sem{r(g)}$. The same argument gives V1 for every
rule.
Machine-checked: \mbox{\texttt{VF2R.mono}}, \mbox{\texttt{alerts\_mono}}, \mbox{\texttt{v1\_of\_atoms}}. Likewise, enlarging $N$ shrinks
$\sem{(P,N)}$, the tier inclusion of \S\ref{sec:tiers} (\mbox{\texttt{VF2R.tier\_inclusion}}).
\end{proof}

\begin{restated}{Corollary~\ref{cor:down} (Downward-closed feasibility)}
V1 holds for every state. V2, V3, V4 are \emph{downward closed}: if $g\lat g'$ and $r(g')\in\mathrm{Feas}$, then $r(g)$
satisfies V2--V4. Hence every rule more specific than a feasible rule is feasible.
\end{restated}
\begin{proof}
V1 is the last claim of Lemma~\ref{lem:mono}. Let $g\lat g'$ with $r(g')$ feasible. By Lemma~\ref{lem:mono},
$\sem{r(g)}\subseteq\sem{r(g')}$, so $\fix\notin\sem{r(g')}$ gives V2 for $r(g)$, and the cardinality claim with
$C=C_{\text{bg}}$ and $C=A$ gives V3 and V4. For rules $r\lesssim r'$ (in particular $r\preceq r'$) with $r'$ feasible,
the proof of Lemma~\ref{lem:mono} gives the same inclusion and V1, so $r$ is feasible.
Machine-checked: \mbox{\texttt{VF2R.down\_v234}}, \mbox{\texttt{down\_feasible}}.
\end{proof}

\begin{lemma}[One-step maximality]\label{lem:onestep}
A feasible rule $r$ is maximal iff none of its one-step generalizations is feasible.
\end{lemma}
\begin{proof}
($\Rightarrow$) A one-step generalization $r''$ of $r$ has $r\prec r''$. ($\Leftarrow$) Suppose $r\prec r'$ with $r'$
feasible. A chain of at least one step leads from $r$ to $r'$, and its first step $r''$ has $r''\preceq r'$, so it is
feasible by Corollary~\ref{cor:down}.
\end{proof}

\subsection{Hardness}
\begin{restated}{Theorem~\ref{thm:hard} (Hardness of the smallest feasible rule)}
Deciding whether a seed admits a feasible rule with at most $m\ge1$ positive atoms is NP-complete, even with a single
abstraction level, $N^\star$ fixed and no snapshot. For every $\epsilon>0$, the least $m$ is not approximable within
$(1-\epsilon)\ln|C_{\text{bg}}|$ unless P$=$NP.
\end{restated}
\begin{proof}
An instance consists of the seed, $\mathcal{A}$, $C_{\text{bg}}$, $A$, $K$, $K_A$ and $m$; LS is not used.

\runin{Membership.} A set $P\subseteq\mathcal{A}$ with $1\le|P|\le m$ is a polynomial certificate: V1--V4
are checked by evaluating Definition~\ref{def:sem} on $\vuln$, $\fix$, $C_{\text{bg}}$ and $A$.

\runin{Hardness.} Fix any $K\ge0$. Let $(U,\{S_1,\dots,S_d\},m)$ be a \textsc{Set Cover} instance with
$U=\bigcup_jS_j\neq\emptyset$. Use the single level 1 and statements $a_1,\dots,a_d$, $n^\star$ and $z_1,\dots,z_{|U|+K}$
with pairwise different forms (e.g.\ calls to distinct functions). Let $\vuln$ consist of $a_1,\dots,a_d$ and
$\fix$ of $\vuln$ plus $n^\star$, so $\mathcal{A}=\{a_1,\dots,a_d\}$ and $N_{\text{fix}}=N^\star=\{n^\star\}$. Let $A=\emptyset$, and let $C_{\text{bg}}$ contain, for each $u\in U$, a function
$f_u$ with statements $\{a_j : u\notin S_j\}$, and $K$ \emph{padding} functions with statements $a_1,\dots,a_d$; each
function also gets a private $z_i$, so that they are pairwise distinct. Consider a rule with $P=\{a_j : j\in J\}$, $J\neq\emptyset$. V1 holds since $\vuln$ contains every $a_j$ and not
$n^\star$, V2 since $\fix$ contains $n^\star$, and V4 since $A=\emptyset$. No function of $C_{\text{bg}}$ contains $n^\star$, so the rule matches
all $K$ padding functions, and matches $f_u$ iff $u\notin S_j$ for all $j\in J$. Hence V3 holds iff no $f_u$ is
matched, iff $\{S_j\}_{j\in J}$ covers $U$. Feasible rules with $|P|\le m$ are thus exactly the covers of size at most $m$, and the construction is polynomial.

\runin{Inapproximability.} The correspondence preserves size, so an algorithm returning a feasible rule within factor
$(1-\epsilon)\ln|C_{\text{bg}}|$ of the least size yields a cover within $(1-\epsilon)\ln(|U|+K)$ of the optimum. This
is at most $(1-\epsilon/2)\ln|U|$ once $|U|\ge u_0(\epsilon,K)$, and instances with $|U|<u_0$ are solved exactly in
polynomial time, since an optimal cover has at most $|U|$ sets. This contradicts the
$(1-\epsilon/2)\ln|U|$ inapproximability of \textsc{Set Cover}~\cite{feige1998,dinur2014} unless P$=$NP.
\end{proof}

\subsection{Enumeration}
\begin{restated}{Theorem~\ref{thm:complete} (Correctness and completeness)}
Assume level subsumption. (i) Every rule Algorithm~\ref{alg:enum} returns is feasible. (ii) If the cap of $4\cdot10^5$ atom pairs on line~2 is
not reached, $F$ is the set of all feasible rules with at most two positive atoms, and $M$ is exactly the set of maximal
feasible rules with at most two positive atoms. (iii) For every slot $s_i$, $\{\ell : (\{(\ell,\alpha_\ell(s_i))\},N^\star)\in\mathrm{Feas}\}$
is an initial segment of the faithful levels of $s_i$.
\end{restated}
\begin{proof}
(i) The algorithm returns rules of $M\subseteq F$, and lines 1--2 put only feasible rules into $F$; LS is not used.
(ii) Without truncation, lines 1--2 test every $P\subseteq\mathcal{A}$ with $1\le|P|\le2$, so $F=\{r\in\mathrm{Feas} : |P|\le2\}$. By line~3, $r\in M$ iff $r\in F$ and no one-step generalization of $r$ is feasible, iff $r\in F$ is maximal (Lemma~\ref{lem:onestep}). (iii) Let $\ell<\ell'$ be faithful levels of $s_i$ with the rule at
$\ell'$ feasible. Then $(\ell,\alpha_\ell(s_i))\le(\ell',\alpha_{\ell'}(s_i))$, so the rule at $\ell$ is $\lesssim$ the
rule at $\ell'$ and feasible by Corollary~\ref{cor:down}.
Machine-checked: (iii) only, \mbox{\texttt{VF2R.levels\_initial\_segment}}.
\end{proof}

\begin{restated}{Theorem~\ref{thm:ceiling} (Witness and ceiling)}
Assume $\mathcal{A}_p\neq\emptyset$. Some feasible rule with negatives $N^\star$ fires on $p$ iff
$p$ matches no atom of $N^\star$ and $(\mathcal{A}_p,N^\star)$ is feasible. Under level subsumption, every such $p$ is matched by a maximal
feasible rule whose atoms lie in $\mathcal{A}_p$.
\end{restated}
\begin{proof}
Let $r_p=(\mathcal{A}_p,N^\star)$, a rule since
$\mathcal{A}_p\neq\emptyset$. ($\Rightarrow$) Let $r=(P,N^\star)$ be feasible with $p\in\sem{r}$. By
Definition~\ref{def:sem}, $p$ matches every atom of $P\subseteq\mathcal{A}$ and none of $N^\star$, so
$P\subseteq\mathcal{A}_p$. Then $r_p\lesssim r$ using only $a\le a$, so $r_p$ is feasible by
Corollary~\ref{cor:down}, without LS. ($\Leftarrow$) $r_p$ is feasible, and
$p\in\sem{r_p}$ because $p$ matches every atom of $\mathcal{A}_p$ and none of $N^\star$.

\emph{Maximal rule.} Let $p$ be as in the equivalence, and let $\mathcal{F}_p$ be the set of feasible rules with
positive atoms in $\mathcal{A}_p$. It contains $r_p$ and is finite, so it has a $\preceq$-maximal element
$r^\star=(P^\star,N^\star)$. $\mathcal{A}_p$ is closed under $a\mapsto a^+$ by~($\dagger$), so every one-step
generalization of $r^\star$ has its positive atoms in $\mathcal{A}_p$; if one were feasible it would lie in
$\mathcal{F}_p$ strictly above $r^\star$. Hence none is, and $r^\star$ is maximal by Lemma~\ref{lem:onestep}. Finally
$p\in\sem{r^\star}$, since $P^\star\subseteq\mathcal{A}_p$ and $p$ matches no atom of $N^\star$.
Machine-checked: the equivalence only (\mbox{\texttt{VF2R.witness\_iff}}, without LS).
\end{proof}

\begin{corollary}[Selection]\label{cor:select}
Let $\mathcal{M}$ be the set of maximal feasible rules (with negatives $N^\star$) and $R$ a finite set of recurrences.
Then $R\cap\bigcup_{r\in\mathcal{M}}\sem{r}$ is the set of recurrences on which some feasible rule fires. Choosing $k$
rules of $\mathcal{M}$ to maximize $|R\cap\bigcup\sem{r}|$ is \textsc{Max $k$-Coverage}: greedy selection is within
$1-1/e$ of the optimum, and a factor $1-1/e+\epsilon$ is NP-hard for every $\epsilon>0$.
\end{corollary}
\begin{proof}
($\subseteq$) Maximal rules are feasible. ($\supseteq$) If a feasible $(P,N^\star)$ fires on $p$, then
$\emptyset\neq P\subseteq\mathcal{A}_p$ and Theorem~\ref{thm:ceiling} gives a rule of $\mathcal{M}$ matching $p$. The
objective is a coverage function, for which greedy selection achieves $1-1/e$~\cite{nemhauser1978}. Conversely, let $T_1,\dots,T_d\subseteq R$ and $k$ be a \textsc{Max $k$-Coverage}
instance. As in Theorem~\ref{thm:hard}, use one level, $\vuln$ with statements $a_1,\dots,a_d$, $\fix$ equal to $\vuln$
plus $n^\star$, and $C_{\text{bg}}=A=\emptyset$; let each $p\in R$ be a function with statements $\{a_j : p\in T_j\}$
and a private statement. Every rule is feasible. A single-atom rule has no one-step generalization
and is maximal by Lemma~\ref{lem:onestep}; a larger rule has a feasible drop and is not. Hence
$\mathcal{M}=\{(\{a_j\},N^\star)\}_{j\le d}$ with $\sem{(\{a_j\},N^\star)}\cap R=T_j$, and the selection problem is the
given instance, for which the factor $1-1/e+\epsilon$ is NP-hard~\cite{feige1998}.
\end{proof}

\subsection{Held-out guarantees}
\begin{restated}{Theorem~\ref{thm:bound} (Held-out alert bound)}
With probability at least $1-\delta$ over the split, simultaneously for every rule $r\in\mathcal{R}_s$ that alerts in at most
$K_A$ files of half $A$, the number $u_B$ of files of $B_{\text{snap}}$ in which it alerts satisfies
\begin{align*}
  u_B &\le b_r,\\ b_r&=\min\bigl\{b\in\mathbb{N} : \Pr[\mathrm{Bin}(b{+}K_A{+}1,\tfrac12)\le K_A]\le e^{-\Lambda_r}\bigr\}\\
  &\le \bigl\lceil K_A - 1 + \Lambda_r + \sqrt{\Lambda_r^2 + 4\Lambda_r K_A}\,\bigr\rceil,\\
  \Lambda_r&=\ln\frac{1}{\pi(r)\,\delta}.
\end{align*}
\end{restated}
\begin{proof}
Write $\beta(b)=\Pr[\mathrm{Bin}(b{+}K_A{+}1,\tfrac12)\le K_A]$. For $Z_j\sim\mathrm{Bin}(j,\tfrac12)$: (a) $\Pr[Z_j\le c]$ is non-increasing and $\Pr[Z_j\ge c]$ non-decreasing in $j$
(add a fair bit); (b) $\Pr[Z_j\le c]=\Pr[Z_j\ge j-c]$ (symmetry).

\runin{Weights.} $\mathcal{R}_s$ and $\pi$ depend on the seed only, not on the split. There are $\binom{n_\vuln}{m}$ sets $P$ of size $m$. If $N^\star\subseteq N_{\text{fix}}$, there are $2^{|N_{\text{fix}}|}$ sets $N$; otherwise $N_{\text{fix}}=\emptyset$ and $N\in\{\emptyset,N^\star\}$. Either way the rules with $|P|=m$ have total weight at most $2^{-m}$, and $\sum_{r\in\mathcal{R}_s}\pi(r)\le\sum_{m=1}^{n_\vuln}2^{-m}<1$.

\runin{Closed form, and $b_r$ is well defined.} Let $b\ge K_A-1$ and $w=b-K_A+1\ge0$. Hoeffding's inequality for
$b+K_A+1=w+2K_A$ fair bits, at deviation $w/2$ below the mean, gives $\beta(b)\le\exp(-w^2/(2(w+2K_A)))$. The right side
is at most $e^{-\Lambda_r}$ iff $w^2-2\Lambda_rw-4\Lambda_rK_A\ge0$, iff
$w\ge\Lambda_r+\sqrt{\Lambda_r^2+4\Lambda_rK_A}$ (as $\Lambda_r>0$), which holds for
$b=\lceil K_A-1+\Lambda_r+\sqrt{\Lambda_r^2+4\Lambda_rK_A}\,\rceil$. So $b_r$ exists, and $b_r\le b$.

\runin{One rule.} Fix $r\in\mathcal{R}_s$ and a matcher (the reference semantics or a backend) that decides each file on its own. The set $H$ of snapshot
files in which $r$ alerts then does not depend on the split; let $h=|H|$. Then $Z=|H\cap A|\sim\mathrm{Bin}(h,\tfrac12)$ and
$u_B=h-Z$. We show $\Pr[E_r]\le\beta(b_r)$ for $E_r=\{Z\le K_A,\ h-Z\ge b_r+1\}$. If $h\le b_r$, $E_r=\emptyset$. If
$h\ge b_r+K_A+1$, then $\Pr[E_r]\le\Pr[Z\le K_A]\le\beta(b_r)$ by (a). If $b_r+1\le h\le b_r+K_A$, then
$E_r=\{Z\le h-b_r-1\}$ because $h-b_r-1<K_A$, and
$\Pr[E_r]=\Pr[Z\ge b_r+1]\le\Pr[Z_{b_r+K_A+1}\ge b_r+1]=\beta(b_r)$ by (b), (a) and (b).

\runin{All rules.} By definition of $b_r$, $\beta(b_r)\le e^{-\Lambda_r}=\pi(r)\delta$. The union bound over the finite
set $\mathcal{R}_s$ gives $\Pr[\exists r:E_r]\le\delta\sum_r\pi(r)\le\delta$. Outside this event, every
$r\in\mathcal{R}_s$ with at most $K_A$ alerting files in $A$ has $u_B\le b_r$.
\end{proof}

\begin{restated}{Proposition~\ref{prop:cert} (Hold-out certificate)}
Let $r$ be a function of $A$, the seed and $C_{\text{bg}}$ only. If, given these inputs and $n_{B'}$, the files of $B'$
are i.i.d.\ draws from $\mathcal{D}$, then with probability at least $1-\delta$ over these draws, $p_r\le\bar p_\delta(u_{B'},n_{B'})$, the
one-sided Clopper--Pearson upper bound for $u_{B'}$ alerting files among $n_{B'}$.
\end{restated}
\begin{proof}
Condition on $A$, the seed, $C_{\text{bg}}$ and $n_{B'}$. Then $r$ and $p_r$ are fixed and, by hypothesis, the files of
$B'$ are still i.i.d.\ draws from $\mathcal{D}$, each alerting with probability $p_r$; so
$u_{B'}\sim\mathrm{Bin}(n_{B'},p_r)$. Let $G_p(u)=\Pr[\mathrm{Bin}(n_{B'},p)\le u]$, which is non-increasing in $p$. By
definition, $\bar p_\delta(u,n_{B'})=\sup\{p : G_p(u)\ge\delta\}$ (equal to $1$ if $u=n_{B'}$). If
$p_r>\bar p_\delta(u_{B'},n_{B'})$, then $G_{p_r}(u_{B'})<\delta$. Let $u^\circ$ be the largest $u$ with
$G_{p_r}(u)<\delta$ (if none exists, the event is empty). As $G_{p_r}$ is non-decreasing in $u$, the event is contained in $\{u_{B'}\le u^\circ\}$, of probability $G_{p_r}(u^\circ)<\delta$. This holds for every value of the conditioning
variables, hence unconditionally. For
$u_{B'}=0$, $G_p(0)=(1-p)^{n_{B'}}\ge\delta$ iff $p\le1-\delta^{1/n_{B'}}$.
\end{proof}

%% file: sections/appendix_eval.tex
\section{Additional Results}
\label{app:eval}
\parhead{C benchmark}\label{app:bench} From 18 C projects on GitHub whose commit messages cite CVEs, we keep non-merge commits that name a CVE and modify at most three \texttt{.c} files. A prior-release seed changes exactly one function body after normalization, as in PrimeVul~\cite{ding2025primevul}, without duplicates. Prior-release recurrences follow V-SZZ~\cite{bao2022vszz} (\S\ref{sec:eval-setup}). Sibling seeds come from CVE commits that change 2 to 12 functions. Functions whose fix
shapes (L2 atoms added and removed) have Jaccard similarity of at least 0.5 form a group of one seed and its siblings. This yields 136 sibling and 290 prior-release seeds.

\parhead{C++ benchmark} Of 51 OSS-Fuzz and popular C++ projects, 36 yield 406 CVE-fix seeds (${\le}30$ per project and recurrence kind), with 1{,}169 recurrences and 684 fixed versions built as for C. $C_{\text{bg}}$ has 4{,}000 functions from 12 other projects. Of 100 sampled siblings, 92 fix the seed's flaw (71 by fix-pattern classification~\cite{pan2009fixpatterns}, 29 read). On C++, Qwen2.5-Coder-32B$\times$12 recalls 0.401 with no verifier (146.6 held-out alerts per fix) and 0.145 behind V1--V4 (0.1). 

\begin{table}[!htbp]\centering\footnotesize\renewcommand{\arraystretch}{0.74}
\caption{Recurrence detectors on their own corpora (test seeds; \textsc{Movery}: 17 in its DB). Recall (prec.); $(n)$: positives.}
\label{tab:recurrence}
\setlength{\tabcolsep}{1.5pt}
\begin{tabular}{lccc}
\toprule
Corpus & Baseline & Engine & Search \\
\midrule
\textsc{Fire}, prior rel. & 0.733 (0.985) & 0.647 (0.860) & \textbf{0.878} (0.657) \\
\textsc{Fire}, siblings & 0.071 (1.00) & 0.398 (0.763) & \textbf{0.584} (0.508) \\
\textsc{Movery}, prior rel.\ (21) & 0.762 & 0.286 & \textbf{1.000} \\
\textsc{Movery}, sib.\ in DB (12) & \textbf{1.000} & 0.250 & 0.417 \\
\textsc{Movery}, sib.\ not in DB (19) & \textbf{0.368} & 0.316 & 0.316 \\
\bottomrule
\end{tabular}
\end{table}

\begin{table}[!htbp]\centering\footnotesize\renewcommand{\arraystretch}{0.74}
\caption{Micro test recall by recurrence and token Jaccard $J$ to $v$. ReD.: \textsc{ReDeBug}; NC: near-clone; Eng.+Cl.: engine + Claude~$\times12$.}
\label{tab:strat}
\setlength{\tabcolsep}{1.5pt}
\begin{tabular}{lrcccccc}
\toprule
Recurrence & $n$ & \textsc{Vuddy} & ReD. & NC & Engine & Search & Eng.+Cl. \\
\midrule
Prior, $J>0.9$            & 458 & 0.046 & 0.638 & 0.769 & 0.672 & 0.884 & 0.978 \\
Prior, $J\le 0.9$          &  81 & 0.000 & 0.580 & 0.753 & 0.506 & 0.840 & 0.889 \\
Sibling, $J>0.5$          &  68 & 0.015 & 0.191 & 0.765 & 0.397 & 0.632 & 0.794 \\
Sibling, $J\le 0.5$        &  45 & 0.089 & 0.111 & 0.022 & 0.400 & 0.511 & 0.511 \\
\midrule
All                      & 652 & 0.040 & 0.548 & 0.715 & 0.604 & 0.827 & 0.916 \\
\bottomrule
\end{tabular}
\end{table}

\begin{table}[!htbp]\centering\footnotesize\renewcommand{\arraystretch}{0.74}
\caption{Enumerate or climb (fixed $N^\star$; all rows add the engine's rule). Generality: feasible rules by size, level. Relevance: maximal rules by link to the fix. Rules: deployed per fix. Sib., Prior: recall at $J{\le}0.5$, $J{\le}0.9$.}
\label{tab:lattice}
\setlength{\tabcolsep}{1.6pt}
\begin{tabular}{lcccccc}
\toprule
& Recall (dev) & Prec. & Rules & $B_{\text{snap}}$ & Sib. & Prior \\
\midrule
Engine only                 & \RECengine\,(\RECengineDev) & 0.85 & 0.7 & 0.27 & 0.400 & 0.506 \\
3 climbs, 4 level limits & 0.678\,(0.654) & 0.69 & 9.1 & 1.25 & 0.400 & 0.815 \\
Generality, top 1           & 0.625\,(0.608) & 0.75 & 1.4 & 0.69 & 0.400 & 0.679 \\
Generality, top 12          & 0.708\,(0.716) & 0.60 & 9.6 & 3.23 & 0.489 & 0.827 \\
Relevance, top 1            & 0.692\,(0.648) & 0.85 & 1.5 & 0.44 & 0.489 & 0.716 \\
Relevance, top 3            & 0.714\,(0.692) & 0.75 & 2.9 & 1.03 & 0.489 & 0.815 \\
Relevance, top 12 (search)   & \textbf{\RECsearch}\,(\RECsearchDev) & 0.63 & 8.6 & 3.30 & \textbf{0.511} & \textbf{0.840} \\
\bottomrule
\end{tabular}
\end{table}

\parhead{Baselines in detail} Table~\ref{tab:recurrence} compares search with \textsc{Fire} and \textsc{Movery} on their own corpora. Without OpenSSL (57\% of the test seeds), search recalls 0.708 and the near-clone search 0.504. We add two compatibility fixes to \textsc{Fire}'s release.

\parhead{The near-clone search in detail}\label{app:nc} On C, this supplementary baseline (\S\ref{sec:eval-setup}) recovers 0.618 at local precision 0.97 with 0.26 held-out alerts per fix; search finds a significant $+0.113$ more (also by project), at held-out precision 0.35 against 0.87. At a matched budget, search's top 1 and top 3 rules give 0.692 at 0.44 held-out alerts ($+0.074$, not significant) and 0.714 at 1.03 ($+0.096$, significant). Without twins, search leads $+0.084$ (not significant; positive in 99.5\% of 1{,}000 random halvings of the 193 CVE or twin groups, median $+0.114$). On C++ and later C, it recalls 0.598 and 0.640 (search $+0.172$, significant by project, and $+0.105$, significant by seed only), and at threshold 0.4 it reaches 0.665 and 0.713 with 2.59 and 4.35 held-out alerts, below search's top 3 rules (0.715 at 2.21, 0.718 at 1.75).

\parhead{Cross-backend, $B'$, other repositories} Of the 3{,}616 rules that pass V1--V3 on Semgrep, 3{,}344 compile to Coccinelle and 2{,}130 pass V1--V2 there, with recall 0.769 (Semgrep) and 0.787 (Coccinelle) on the 113 test seeds where a rule verifies on both. On $B'$, 90\% of rules are certified at most 65.8 per thousand, and the union of a fix's rules alerts in 1.63 files per fix. Without re-running V4, 1{,}781 of the 2{,}182 deployed rules fire in 9{,}455 of the 14{,}778 scanned repositories other than the 17 upstream ones.

\parhead{Code written later} We dated each snapshot (mid-October 2026) from its files' history and kept the functions added or changed in \texttt{.c} files up to mid-November, in 1{,}563 files (from 4 in libxml2 to 510 in FFmpeg). The 1{,}644 rules of the 173 test seeds there alert in 1.0 later files per thousand (2.1 on $B_{\text{snap}}$), 98\% stay below their certificate, and none alerts in more than 5 files. Theorem~\ref{thm:bound} does not apply, since later code is not a random half.

\parhead{Porting the fix} We port the seed's fix to the 132 siblings the rules find, symbolically or with Qwen2.5-Coder-32B, and keep a patch that parses, silences the rules and contains $n^\star$ (so the matched pattern is gone). The model's patch equals the maintainers' fix for 55\%. A patch is kept for 74\%, and 67\% of the kept and 27\% of the rejected model patches are correct. Symbolic transfer applies to 50\% and is correct on 35\%.

\parhead{A fresh split after freezing the design} We drew one salt for the hashed path, which moves 52\% of the functions to the other half, so Theorem~\ref{thm:bound} holds for this split exactly. Re-running Algorithm~\ref{alg:enum} on the new $A$, the engine reaches test recall 0.537 with 0.44 held-out alerts per fix, search 0.726 with 3.49 at precision 0.63 (a significant $+0.189$), and engine + Claude~$\times12$ behind the verifier 0.823 with 1.55. All 1{,}689 deployed rules stay within their bound (median 24 files, maximum observed 15).

\parhead{Enumerate or climb} Ranking by generality deploys almost only single atoms (4{,}797 of 4{,}974). At $k{=}12$ the relevance order leads by $+0.023$, with an interval that touches zero. Of the 108 recurrences that Claude~$\times12$ reaches and search misses, 79 lie within the ceiling and 29 beyond it.

\parhead{Proposers} On the 114 test fixes without a dev twin, engine + Claude~$\times12$ recalls 0.769 (a significant $+0.105$ over search), and with self-trained models 0.692.\label{app:memo} Dropping the 2 later C fixes that \texttt{claude-opus-5-5} knew despite its June 2026 training cutoff~\cite{anthropic2026models} changes nothing. On Linux v7.3, the four alerts that the rules for KNighter's commits raise outside the seeds' functions are not new bugs. QLCoder on C\label{app:qlc} differs only in its language bindings; its agent saw only the seed's hunks, offline, and used 2.9M tokens (\$2.81) per fix, against 42k (\$0.21) for Claude~$\times12$.